%% file: main.tex
\documentclass[%
 reprint,
nofootinbib,
 amsmath,amssymb,
 aps,
]{revtex4-2}

\newcommand{\ketzerosp}{\ket{0}_{\mathrm{sp}}}
\newcommand{\ketonesp}{\ket{1}_{\mathrm{sp}}}
\newcommand{\ketzeroph}{\ket{0}_{\mathrm{ph}}}
\newcommand{\ketoneph}{\ket{1}_{\mathrm{ph}}}

\input{sections/pre_commands}

\begin{document}

\title{CSS Floquet Codes in a Spin-Photon Hybrid Architecture}

\author{Théo Dessertaine}
\affiliation{Quandela, 7 rue Leonard de Vinci, 91300 Massy}

\author{Pierre Colonna d'Istria}
\affiliation{Quandela, 7 rue Leonard de Vinci, 91300 Massy}

\author{Samuel T. Mister}
\affiliation{Quandela, 7 rue Leonard de Vinci, 91300 Massy}






\author{Boris Bourdoncle}
\affiliation{Quandela, 7 rue Leonard de Vinci, 91300 Massy}

\date{\today}

\begin{abstract}
Hybrid spin-photon architectures offer a route to scalable quantum computing by combining stationary spin qubits and photonic interconnects. Their native parity measurements make them particularly well suited to Floquet codes. Here, we investigate the CSS honeycomb Floquet code implemented on the spin-optical quantum computing architecture. We account for photon loss, photon distinguishability, spin decoherence, photon emission errors and single-qubit gate errors. Our numerical simulations show that the photon loss threshold is on par with the value predicted by a percolation-theory analysis, and that the decoherence and distinguishability thresholds are the highest reported to date for a hybrid spin-photon platform. Moreover, we show that repeating parity checks further improves distinguishability tolerance but reduces loss tolerance. We therefore introduce an adaptive protocol that uses heralded loss events to decide when to acquire additional measurement records within a fixed time budget. The protocol approximately follows, and in some regimes exceeds, the fault-tolerant envelope of the fixed repetition schedules. Finally, we benchmark CSS hyperbolic Floquet codes against photon loss, photon distinguishability and spin decoherence, and show that they are promising candidates for optically connected spin architectures, as they combine high thresholds and a nonzero asymptotic encoding rate.
\end{abstract}

\maketitle


\input{sections/sec_introduction}
\input{sections/sec_spoqc_error_model}
\input{sections/sec_floquet_code}

\input{sections/sec_results}
\input{sections/sec_conclusion}
\input{sections/sec_misc_end}

\bibliography{bibliography}

\pagebreak
\makeatletter
\onecolumngrid
\def\set@footnotewidth{\set@footnotewidth@one}
\appendix

\input{sections/appendices/ap_error_modeling}

\input{sections/appendices/ap_rus_gate}
\input{sections/appendices/ap_spam}
\input{sections/appendices/ap_adaptive_rus}

\input{sections/appendices/ap_simulations}

\end{document}

%% file: sections/pre_commands.tex
\usepackage{graphicx,physics, mathrsfs, dsfont, enumitem} 
\usepackage{abraces}%
\usepackage{dcolumn}
\usepackage{bm}
\usepackage{hyperref}
\usepackage{tikz}
\usepackage{xstring}
\usepackage{comment}
\allowdisplaybreaks
\usetikzlibrary{quantikz2, backgrounds, positioning}

\newcommand{\Id}{\mathsf{I}}
\newcommand{\X}{\mathsf{X}}
\newcommand{\Y}{\mathsf{Y}}
\newcommand{\Z}{\mathsf{Z}}

\newcommand{\CZ}{\mathsf{CZ}}
\newcommand{\mzz}{\mathsf{M}_{ZZ}}

\tikzset{anchor properly/.style = {baseline={([yshift=-.5ex]current bounding box.center)}}}

\newcommand{\ketc}[1]{\ensuremath{\left|#1\right)}}

\newcommand{\fourvac}{\ensuremath{\ketbra{\overline{0}}}}

\usetikzlibrary{arrows.meta,calc, patterns.meta, fadings}

\definecolor{hcRed}{RGB}{202,55,55}
\definecolor{hcGreen}{RGB}{32,145,88}
\definecolor{hcBlue}{RGB}{45,95,190}
\colorlet{hcRedFace}{hcRed!20}
\colorlet{hcGreenFace}{hcGreen!20}
\colorlet{hcBlueFace}{hcBlue!20}

\newcommand{\EdgeColor}[1]{\csname HCstroke#1\endcsname}
\newcommand{\FaceColor}[1]{\csname HCface#1\endcsname}

\newcommand{\FaceEdgeA}[1]{\csname HCedgeA#1\endcsname}
\newcommand{\FaceEdgeB}[1]{\csname HCedgeB#1\endcsname}

\def\latticeR{0.48}       
\def\operatorR{0.3}       
\def\edgeHalfLength{0.20} 

\def\isgElementGap{0.25}   
\def\isgWedgePadding{0.12} 
\def\isgWedgeDepth{0.13}   
\def\isgSequenceGap{0.40}  
\def\isgBetweenRows{1.00}  

\newcommand{\UpdateISGGeometry}{%
  \pgfmathsetmacro{\ISGContentWidth}{%
    2*\edgeHalfLength + 6*\operatorR + 3*\isgElementGap}%
  \pgfmathsetmacro{\ISGContentLeft}{-0.5*\ISGContentWidth}%
  \pgfmathsetmacro{\ISGContentRight}{0.5*\ISGContentWidth}%

  \pgfmathsetmacro{\ISGEdgeX}{\ISGContentLeft + \edgeHalfLength}%
  \pgfmathsetmacro{\ISGCommaOneX}{%
    \ISGContentLeft + 2*\edgeHalfLength + 0.5*\isgElementGap}%
  \pgfmathsetmacro{\ISGRedX}{%
    \ISGContentLeft + 2*\edgeHalfLength + \isgElementGap + \operatorR}%
  \pgfmathsetmacro{\ISGCommaTwoX}{%
    \ISGRedX + \operatorR + 0.5*\isgElementGap}%
  \pgfmathsetmacro{\ISGGreenX}{\ISGRedX + 2*\operatorR + \isgElementGap}%
  \pgfmathsetmacro{\ISGCommaThreeX}{%
    \ISGGreenX + \operatorR + 0.5*\isgElementGap}%
  \pgfmathsetmacro{\ISGBlueX}{\ISGGreenX + 2*\operatorR + \isgElementGap}%

  \pgfmathsetmacro{\ISGWedgeHalfHeight}{%
    max(0.43,0.8660254*\operatorR + 0.08)}%
  \pgfmathsetmacro{\ISGWedgeLeftArm}{\ISGContentLeft - \isgWedgePadding}%
  \pgfmathsetmacro{\ISGWedgeLeftTip}{\ISGWedgeLeftArm - \isgWedgeDepth}%
  \pgfmathsetmacro{\ISGWedgeRightArm}{\ISGContentRight + \isgWedgePadding}%
  \pgfmathsetmacro{\ISGWedgeRightTip}{\ISGWedgeRightArm + \isgWedgeDepth}%
  \pgfmathsetmacro{\ISGHalfWidth}{\ISGWedgeRightTip}%
  \pgfmathsetmacro{\ISGWidth}{2*\ISGHalfWidth}%
  \pgfmathsetmacro{\ISGAnchorHeight}{2*\ISGWedgeHalfHeight + 0.29}%
  \pgfmathsetmacro{\ISGLabelY}{\ISGWedgeHalfHeight + 0.21}%

  \pgfmathsetmacro{\ISGOneX}{-3.10 + \ISGHalfWidth}%
  \pgfmathsetmacro{\ISGCenterStep}{\ISGWidth + \isgSequenceGap}%
  \pgfmathsetmacro{\ISGTwoX}{\ISGOneX + \ISGCenterStep}%
  \pgfmathsetmacro{\ISGThreeX}{\ISGTwoX + \ISGCenterStep}%
  \pgfmathsetmacro{\ISGBottomY}{-(\ISGAnchorHeight + \isgBetweenRows)}%
}
\UpdateISGGeometry

\tikzset{
  lattice edge/.style={line width=1.15pt,line cap=round},
  operator edge/.style={line width=0.75pt,line cap=round},
  flow arrow/.style={-{Stealth[length=2.2mm,width=1.45mm]},line width=0.72pt},
  panel label/.style={font=\bfseries\small,anchor=west},
  isg label/.style={font=\scriptsize,inner sep=0pt},
  isg comma/.style={font=\small,inner sep=0pt},
  hex pauli label/.style={font=\fontsize{4.4}{4.8}\selectfont,inner sep=0pt},
  pauli label/.style={font=\fontsize{3.4}{3.8}\selectfont,
                      inner sep=0.15pt,fill=white,fill opacity=.82,
                      text opacity=1}
}

\newcommand{\StrokeLatticeFace}[2]{%
  \edef\edgeAkey{\FaceEdgeA{#1}}%
  \edef\edgeBkey{\FaceEdgeB{#1}}%

  \edef\comparisonkey{#2}%

  \ifx\edgeAkey\comparisonkey
    \edef\edgeAcolor{\EdgeColor{\edgeAkey}}%
  \else
    \edef\edgeAcolor{\EdgeColor{\edgeAkey}!30}%
  \fi

  \ifx\edgeBkey\comparisonkey
    \edef\edgeBcolor{\EdgeColor{\edgeBkey}}%
  \else
    \edef\edgeBcolor{\EdgeColor{\edgeBkey}!30}%
  \fi
  \draw[lattice edge,draw=\edgeAcolor] (330:\latticeR)--(30:\latticeR);
  \draw[lattice edge,draw=\edgeBcolor] (30:\latticeR)--(90:\latticeR);
  \draw[lattice edge,draw=\edgeAcolor] (90:\latticeR)--(150:\latticeR);
  \draw[lattice edge,draw=\edgeBcolor] (150:\latticeR)--(210:\latticeR);
  \draw[lattice edge,draw=\edgeAcolor] (210:\latticeR)--(270:\latticeR);
  \draw[lattice edge,draw=\edgeBcolor] (270:\latticeR)--(330:\latticeR);
  \foreach \a in {-30,30,...,270}
    \fill[black] (\a:\latticeR) circle[radius=1.25pt];
}

\newcommand{\HexOp}[2]{%
  \edef\thisfacecolor{\FaceColor{#1}}%
  \edef\edgeAkey{\FaceEdgeA{#1}}%
  \edef\edgeBkey{\FaceEdgeB{#1}}%
  \edef\edgeAcolor{\EdgeColor{\edgeAkey}}%
  \edef\edgeBcolor{\EdgeColor{\edgeBkey}}%
  \path[fill=\thisfacecolor]
    (0:\operatorR)--(60:\operatorR)--(120:\operatorR)--
    (180:\operatorR)--(240:\operatorR)--(300:\operatorR)--cycle;
  \draw[operator edge,draw=\edgeAcolor] (0:\operatorR)--(60:\operatorR);
  \draw[operator edge,draw=\edgeBcolor] (60:\operatorR)--(120:\operatorR);
  \draw[operator edge,draw=\edgeAcolor] (120:\operatorR)--(180:\operatorR);
  \draw[operator edge,draw=\edgeBcolor] (180:\operatorR)--(240:\operatorR);
  \draw[operator edge,draw=\edgeAcolor] (240:\operatorR)--(300:\operatorR);
  \draw[operator edge,draw=\edgeBcolor] (300:\operatorR)--(0:\operatorR);
  \foreach \a in {0,60,...,300}
    \fill[black] (\a:\operatorR) circle[radius=1pt];
  \node[hex pauli label] at (0,0) {$#2$};
}

\newcommand{\EdgeOp}[2]{%
  \edef\thisedgecolor{\EdgeColor{#1}}%
  \draw[operator edge,draw=\thisedgecolor]
    (-\edgeHalfLength,0)--(\edgeHalfLength,0);
  \fill[black] (-\edgeHalfLength,0) circle[radius=1.0pt];
  \fill[black] ( \edgeHalfLength,0) circle[radius=1.0pt];
  \node[pauli label,above=1.2pt] at (-\edgeHalfLength,0) {$#2$};
  \node[pauli label,above=1.2pt] at ( \edgeHalfLength,0) {$#2$};
}

\newcommand{\ISGPlaceholder}[1]{%
  \draw[line width=.65pt]
    (\ISGWedgeLeftArm, \ISGWedgeHalfHeight)--
    (\ISGWedgeLeftTip,0)--
    (\ISGWedgeLeftArm,-\ISGWedgeHalfHeight);
  \draw[line width=.65pt]
    (\ISGWedgeRightArm, \ISGWedgeHalfHeight)--
    (\ISGWedgeRightTip,0)--
    (\ISGWedgeRightArm,-\ISGWedgeHalfHeight);
  \node[font=\small] at (0,0) {$\cdots$};
}

\newcommand{\ISGCSSOne}{%
  \draw[line width=.65pt]
    (\ISGWedgeLeftArm, \ISGWedgeHalfHeight)--
    (\ISGWedgeLeftTip,0) node[left] {$\mathcal{S}_0=$}--
    (\ISGWedgeLeftArm,-\ISGWedgeHalfHeight);
  \draw[line width=.65pt]
    (\ISGWedgeRightArm, \ISGWedgeHalfHeight)--
    (\ISGWedgeRightTip,0)--
    (\ISGWedgeRightArm,-\ISGWedgeHalfHeight);
  \begin{scope}[shift={(\ISGEdgeX,-\ISGEdgeX/10)}]\EdgeOp{r}{X}\end{scope}
  \begin{scope}[shift={(\ISGEdgeX,\ISGEdgeX/10)}]
    \fill[hcRed] (0,0) circle[radius=1pt];
    \node[pauli label, below=1.2pt] at (0,0) {$X$};
    \end{scope}
  \node[isg comma] at (\ISGCommaOneX,0) {$,$};
  \begin{scope}[shift={(\ISGRedX,0)}]\HexOp{g}{Z}\end{scope}
  \node[isg comma] at (\ISGCommaTwoX,0) {$,$};
  \begin{scope}[shift={(\ISGGreenX,0)}]\HexOp{r}{X}\end{scope}
  \node[isg comma] at (\ISGCommaThreeX,0) {$,$};
  \begin{scope}[shift={(\ISGBlueX,0)}]\HexOp{b}{Z}\end{scope}
}

\newcommand{\ISGCSSTwo}{%
  \draw[line width=.65pt]
    (\ISGWedgeLeftArm, \ISGWedgeHalfHeight)--
    (\ISGWedgeLeftTip,0) node[left] {$\mathcal{S}_1=$}--
    (\ISGWedgeLeftArm,-\ISGWedgeHalfHeight);
  \draw[line width=.65pt]
    (\ISGWedgeRightArm, \ISGWedgeHalfHeight)--
    (\ISGWedgeRightTip,0)--
    (\ISGWedgeRightArm,-\ISGWedgeHalfHeight);
  \begin{scope}[shift={(\ISGEdgeX,-\ISGEdgeX/10)}]\EdgeOp{g}{Z}\end{scope}
  \begin{scope}[shift={(\ISGEdgeX,\ISGEdgeX/10)}]
    \fill[hcGreen] (0,0) circle[radius=1pt];
    \node[pauli label, below=1.2pt] at (0,0) {$Z$};
    \end{scope}
  \node[isg comma] at (\ISGCommaOneX,0) {$,$};
  \begin{scope}[shift={(\ISGRedX,0)}]\HexOp{b}{X}\end{scope}
  \node[isg comma] at (\ISGCommaTwoX,0) {$,$};
  \begin{scope}[shift={(\ISGGreenX,0)}]\HexOp{g}{Z}\end{scope}
  \node[isg comma] at (\ISGCommaThreeX,0) {$,$};
  \begin{scope}[shift={(\ISGBlueX,0)}]\HexOp{r}{X}\end{scope}
}

\newcommand{\ISGCSSThree}{%
  \draw[line width=.65pt]
    (\ISGWedgeLeftArm, \ISGWedgeHalfHeight)--
    (\ISGWedgeLeftTip,0) node[left] {$\mathcal{S}_2=$}--
    (\ISGWedgeLeftArm,-\ISGWedgeHalfHeight);
  \draw[line width=.65pt]
    (\ISGWedgeRightArm, \ISGWedgeHalfHeight)--
    (\ISGWedgeRightTip,0)--
    (\ISGWedgeRightArm,-\ISGWedgeHalfHeight);
  \begin{scope}[shift={(\ISGEdgeX,-\ISGEdgeX/10)}]\EdgeOp{b}{X}\end{scope}
  \begin{scope}[shift={(\ISGEdgeX,\ISGEdgeX/10)}]
    \fill[hcBlue] (0,0) circle[radius=1pt];
    \node[pauli label, below=1.2pt] at (0,0) {$X$};
    \end{scope}
  \node[isg comma] at (\ISGCommaOneX,0) {$,$};
  \begin{scope}[shift={(\ISGRedX,0)}]\HexOp{r}{Z}\end{scope}
  \node[isg comma] at (\ISGCommaTwoX,0) {$,$};
  \begin{scope}[shift={(\ISGGreenX,0)}]\HexOp{b}{X}\end{scope}
  \node[isg comma] at (\ISGCommaThreeX,0) {$,$};
  \begin{scope}[shift={(\ISGBlueX,0)}]\HexOp{g}{Z}\end{scope}
}

\newcommand{\ISGCSSFour}{%
  \draw[line width=.65pt]
    (\ISGWedgeLeftArm, \ISGWedgeHalfHeight)--
    (\ISGWedgeLeftTip,0) node[left] {$\mathcal{S}_3=$}--
    (\ISGWedgeLeftArm,-\ISGWedgeHalfHeight);
  \draw[line width=.65pt]
    (\ISGWedgeRightArm, \ISGWedgeHalfHeight)--
    (\ISGWedgeRightTip,0)--
    (\ISGWedgeRightArm,-\ISGWedgeHalfHeight);
  \begin{scope}[shift={(\ISGEdgeX,-\ISGEdgeX/10)}]\EdgeOp{r}{Z}\end{scope}
  \begin{scope}[shift={(\ISGEdgeX,\ISGEdgeX/10)}]
    \fill[hcRed] (0,0) circle[radius=1pt];
    \node[pauli label, below=1.2pt] at (0,0) {$Z$};
    \end{scope}
  \node[isg comma] at (\ISGCommaOneX,0) {$,$};
  \begin{scope}[shift={(\ISGRedX,0)}]\HexOp{g}{X}\end{scope}
  \node[isg comma] at (\ISGCommaTwoX,0) {$,$};
  \begin{scope}[shift={(\ISGGreenX,0)}]\HexOp{r}{Z}\end{scope}
  \node[isg comma] at (\ISGCommaThreeX,0) {$,$};
  \begin{scope}[shift={(\ISGBlueX,0)}]\HexOp{b}{X}\end{scope}
}

\newcommand{\ISGCSSFive}{%
  \draw[line width=.65pt]
    (\ISGWedgeLeftArm, \ISGWedgeHalfHeight)--
    (\ISGWedgeLeftTip,0) node[left] {$\mathcal{S}_4=$}--
    (\ISGWedgeLeftArm,-\ISGWedgeHalfHeight);
  \draw[line width=.65pt]
    (\ISGWedgeRightArm, \ISGWedgeHalfHeight)--
    (\ISGWedgeRightTip,0)--
    (\ISGWedgeRightArm,-\ISGWedgeHalfHeight);
  \begin{scope}[shift={(\ISGEdgeX,-\ISGEdgeX/10)}]\EdgeOp{g}{X}\end{scope}
  \begin{scope}[shift={(\ISGEdgeX,\ISGEdgeX/10)}]
    \fill[hcGreen] (0,0) circle[radius=1pt];
    \node[pauli label, below=1.2pt] at (0,0) {$X$};
    \end{scope}
  \node[isg comma] at (\ISGCommaOneX,0) {$,$};
  \begin{scope}[shift={(\ISGRedX,0)}]\HexOp{b}{Z}\end{scope}
  \node[isg comma] at (\ISGCommaTwoX,0) {$,$};
  \begin{scope}[shift={(\ISGGreenX,0)}]\HexOp{g}{X}\end{scope}
  \node[isg comma] at (\ISGCommaThreeX,0) {$,$};
  \begin{scope}[shift={(\ISGBlueX,0)}]\HexOp{r}{Z}\end{scope}
}

\newcommand{\ISGCSSSix}{%
  \draw[line width=.65pt]
    (\ISGWedgeLeftArm, \ISGWedgeHalfHeight)--
    (\ISGWedgeLeftTip,0) node[left] {$\mathcal{S}_5=$}--
    (\ISGWedgeLeftArm,-\ISGWedgeHalfHeight);
  \draw[line width=.65pt]
    (\ISGWedgeRightArm, \ISGWedgeHalfHeight)--
    (\ISGWedgeRightTip,0)--
    (\ISGWedgeRightArm,-\ISGWedgeHalfHeight);
  \begin{scope}[shift={(\ISGEdgeX,-\ISGEdgeX/10)}]\EdgeOp{b}{Z}\end{scope}
  \begin{scope}[shift={(\ISGEdgeX,\ISGEdgeX/10)}]
    \fill[hcBlue] (0,0) circle[radius=1pt];
    \node[pauli label, below=1.2pt] at (0,0) {$Z$};
    \end{scope}
  \node[isg comma] at (\ISGCommaOneX,0) {$,$};
  \begin{scope}[shift={(\ISGRedX,0)}]\HexOp{r}{X}\end{scope}
  \node[isg comma] at (\ISGCommaTwoX,0) {$,$};
  \begin{scope}[shift={(\ISGGreenX,0)}]\HexOp{b}{Z}\end{scope}
  \node[isg comma] at (\ISGCommaThreeX,0) {$,$};
  \begin{scope}[shift={(\ISGBlueX,0)}]\HexOp{g}{X}\end{scope}
}

\tikzset{
  boundary hatch/.style={
    pattern={
      Lines[
        angle=30,
        distance=2.5pt,
        line width=0.35pt
      ]
    },
    pattern color=lightgray
  },
  boundary dots/.style={
    pattern={
      Dots[
        distance=2.5pt,
        radius=0.45pt
      ]
    },
    pattern color=lightgray
  }
}

\def\BLBlueRegion{%
  ($(30:\latticeR)$) --
  ($(30:2*\latticeR)$)
  to[bend right=25] ($(90:\latticeR)$) -- cycle%
}

\def\BLRedRegion{%
  ($(-30:\latticeR)+(30:2*\latticeR)$) --
  ($(-30:\latticeR)+(30:3*\latticeR)$)
  to[bend right=25] ($(30:2*\latticeR)$) -- cycle%
}

\def\BLGreenRegion{%
  ($(-30:2*\latticeR)+(30:3*\latticeR)$) --
  ($(-30:2*\latticeR)+(30:4*\latticeR)$)
  to[bend right=25]
  ($(-30:\latticeR)+(30:3*\latticeR)$) -- cycle%
}

\newcommand{\drawBoundaryLattice}[2]{%
  \begingroup

    \path[fill=hcBlue!20]  \BLBlueRegion;
    \path[fill=hcRed!20]   \BLRedRegion;
    \path[fill=hcGreen!20] \BLGreenRegion;

    \ifcsname BLdecor#1#2\endcsname
      \csname BLdecor#1#2\endcsname
    \else
      \PackageError{boundary-lattice}
        {Invalid arguments `#1' and `#2'}
        {Use r, g, or b followed by x, y, or z.}
    \fi

  \endgroup
}

\newcommand{\drawBoundaryLatticeSwapped}[2]{%
  \begingroup
    \path[fill=hcGreen!20] \BLBlueRegion;
    \path[fill=hcRed!20] \BLRedRegion;
    \path[fill=hcBlue!20] \BLGreenRegion;
    \ifcsname BLdecor#1#2\endcsname
      \csname BLdecor#1#2\endcsname
    \else
      \PackageError{boundary-lattice}
        {Invalid arguments `#1' and `#2'}
        {Use r, g, or b followed by x, y, or z.}
    \fi
  \endgroup
}

\newcommand{\drawAllBoundaryLattice}[2]{
    \drawBoundaryLattice{#1}{#2}

    \begin{scope}[yscale=-1, yshift=4.5*\latticeR cm, xshift=1.5*1.73*\latticeR cm]
        \drawBoundaryLattice{#1}{#2}
    \end{scope}

    \begin{scope}[rotate=120, xshift=-3*1.73*\latticeR cm]
        \drawBoundaryLattice{#1}{#2}
    \end{scope}

    \begin{scope}[yscale=-1, rotate=240, xshift=-4.5*1.73*\latticeR cm, yshift=4.5*\latticeR cm]
        \drawBoundaryLattice{#1}{#2}
    \end{scope}
}

\def\LatticeHexPath{%
  (330:\latticeR)--(30:\latticeR)--(90:\latticeR)--
  (150:\latticeR)--(210:\latticeR)--(270:\latticeR)--cycle%
}

\tikzfading[
  name=face label outward opacity,
  inner color=transparent!0,
  outer color=transparent!100
]

\newcommand{\drawLattice}[2]{%
  \begingroup

    \ifcsname BLhatch#1#2\endcsname
      \edef\LatticeHatchKey{%
        \csname BLhatch#1#2\endcsname
      }%
      \edef\LatticeDotKey{%
        \csname BLdot#1#2\endcsname
      }%
      \edef\FacePauliLabel{%
        \csname BLPauliUpper#2\endcsname
      }%
    \else
      \PackageError{lattice}
        {Invalid arguments `#1' and `#2'}
        {Use r, g, or b followed by x, y, or z.}%
      \def\LatticeHatchKey{}%
      \def\LatticeDotKey{}%
      \def\FacePauliLabel{?}%
    \fi

    \pgfmathsetmacro{\FaceNodeDiameter}{0.8*\latticeR}%

    \foreach \q in {0,...,3}{%
      \foreach \r in {0,...,3}{%

        \pgfmathtruncatemacro{\faceindex}{mod(\q-\r+30,3)}%

        \ifcase\faceindex
          \def\facekey{r}%
        \or
          \def\facekey{g}%
        \else
          \def\facekey{b}%
        \fi

        \begin{scope}[
          shift={({1.7320508*\latticeR*(\q+0.5*\r)},
                  {-1.5*\latticeR*\r})}
        ]

          \edef\thisfacecolor{\FaceColor{\facekey}}%

          \path[fill=\thisfacecolor] \LatticeHexPath;

          \ifx\facekey\LatticeHatchKey
            \path[boundary hatch] \LatticeHexPath;
          \node[
            circle,
            minimum size={\FaceNodeDiameter cm},
            inner sep=5pt,
            outer sep=0pt,
            fill=\thisfacecolor,
            path fading=face label outward opacity
          ] at (0,0) {};

          \node[
            circle,
            line width=0.35pt,
            minimum size={\FaceNodeDiameter cm},
            inner sep=0pt,
            outer sep=0pt,
            font=\scriptsize
          ] at (0,0) {$\FacePauliLabel$};
          \fi

          \ifx\facekey\LatticeDotKey
            \path[boundary dots] \LatticeHexPath;
          \node[
            circle,
            minimum size={\FaceNodeDiameter cm},
            inner sep=5pt,
            outer sep=0pt,
            fill=\thisfacecolor,
            path fading=face label outward opacity
          ] at (0,0) {};

          \node[
            circle,
            line width=0.35pt,
            minimum size={\FaceNodeDiameter cm},
            inner sep=0pt,
            outer sep=0pt,
            font=\scriptsize
          ] at (0,0) {$\FacePauliLabel$};
          \fi

        \end{scope}
      }%
    }%

    \foreach \q in {0,...,3}{%
      \foreach \r in {0,...,3}{%

        \pgfmathtruncatemacro{\faceindex}{mod(\q-\r+30,3)}%

        \ifcase\faceindex
          \def\facekey{r}%
        \or
          \def\facekey{g}%
        \else
          \def\facekey{b}%
        \fi

        \begin{scope}[
          shift={({1.7320508*\latticeR*(\q+0.5*\r)},
                  {-1.5*\latticeR*\r})}
        ]
          \StrokeLatticeFace{\facekey}{#1}
        \end{scope}

      }%
    }%

  \endgroup
}

\newcommand{\zLogicalFour}[1]{
    \draw[line width=3pt, rounded corners, magenta, draw opacity=0.5] ($(30:2*\latticeR)$)  node[above] {#1} .. controls ($(30:2*\latticeR)+(-90:\latticeR)$) .. ($(30:2*\latticeR)+(-30:\latticeR)+(-90:\latticeR)$)--($(30:2*\latticeR)+(-30:2*\latticeR)+(-90:\latticeR)$) .. controls ($(30:2*\latticeR)+(-30:3*\latticeR)+(-90:\latticeR)$)..
        ($(30:2*\latticeR)+(-30:3*\latticeR)+(-90:2*\latticeR)$) -- ($(30:2*\latticeR)+(-30:3*\latticeR)+(-90:3*\latticeR)$) .. controls ($(30:2*\latticeR)+(-30:3*\latticeR)+(-90:4*\latticeR)$) .. ($(30:2*\latticeR)+(-30:4*\latticeR)+(-90:4*\latticeR)$) -- ($(30:2*\latticeR)+(-30:5*\latticeR)+(-90:4*\latticeR)$);
}

\newcommand{\zLogicalTwo}[1]{
    \draw[line width=3pt, rounded corners, magenta, draw opacity=0.5] ($(30:2*\latticeR)$)  node[above] {#1} -- ($(30:2*\latticeR)+(-30:\latticeR)$) .. controls ($(30:2*\latticeR)+(-30:2*\latticeR)$) .. ($(30:2*\latticeR)+(-30:2*\latticeR)+(-90:\latticeR)$)--($(30:2*\latticeR)+(-30:2*\latticeR)+(-90:2*\latticeR)$) .. controls ($(30:2*\latticeR)+(-30:2*\latticeR)+(-90:3*\latticeR)$)..
        ($(30:2*\latticeR)+(-30:3*\latticeR)+(-90:3*\latticeR)$) -- ($(30:2*\latticeR)+(-30:4*\latticeR)+(-90:3*\latticeR)$) .. controls ($(30:2*\latticeR)+(-30:5*\latticeR)+(-90:3*\latticeR)$) .. ($(30:2*\latticeR)+(-30:5*\latticeR)+(-90:4*\latticeR)$);
}

\newcommand{\zLogicalZero}[1]{
\draw[line width=3pt, rounded corners, magenta, draw opacity=0.5] ($(30:2*\latticeR)+(-30:\latticeR)$) -- ($(30:2*\latticeR)+(-30:\latticeR)+(-90:\latticeR)$) .. controls ($(30:2*\latticeR)+(-30:\latticeR)+(-90:2*\latticeR)$) .. ($(30:2*\latticeR)+(-30:2*\latticeR)+(-90:2*\latticeR)$)--($(30:2*\latticeR)+(-30:3*\latticeR)+(-90:2*\latticeR)$) .. controls ($(30:2*\latticeR)+(-30:4*\latticeR)+(-90:2*\latticeR)$)  ..
    ($(30:2*\latticeR)+(-30:4*\latticeR)+(-90:3*\latticeR)$)--($(30:2*\latticeR)+(-30:4*\latticeR)+(-90:4*\latticeR)$);

    \node[magenta] at ($(30:2*\latticeR)+(-30:\latticeR)+(90:1.1*\latticeR)$) {#1};
}

\newcommand{\xLogicalZero}[1]{
\draw[line width=3pt, rounded corners, teal, draw opacity=0.5] ($(-90:2*\latticeR)$) node[left] {#1} .. controls ($(-90:2*\latticeR)+(30:\latticeR)$) .. ($(-90:2*\latticeR)+(30:\latticeR)+(-30:\latticeR)$) --($(-90:2*\latticeR)+(30:\latticeR)+(-30:2*\latticeR)$) .. controls ($(-90:2*\latticeR)+(30:\latticeR)+(-30:3*\latticeR)$) ..
    ($(-90:2*\latticeR)+(30:2*\latticeR)+(-30:3*\latticeR)$) -- ($(-90:2*\latticeR)+(30:3*\latticeR)+(-30:3*\latticeR)$) .. controls ($(-90:2*\latticeR)+(30:4*\latticeR)+(-30:3*\latticeR)$)  .. ($(-90:2*\latticeR)+(30:4*\latticeR)+(-30:4*\latticeR)$)  -- ($(-90:2*\latticeR)+(30:4*\latticeR)+(-30:5*\latticeR)$); 
}

\newcommand{\xLogicalTwo}[1]{
\draw[line width=3pt, rounded corners, teal, draw opacity=0.5] ($(-90:2*\latticeR)$) node[left] {#1} -- ($(-90:2*\latticeR)+(-30:\latticeR)$).. controls ($(-90:2*\latticeR)+(-30:2*\latticeR)$) .. ($(-90:2*\latticeR)+(30:\latticeR)+(-30:2*\latticeR)$) --($(-90:2*\latticeR)+(30:2*\latticeR)+(-30:2*\latticeR)$) .. controls ($(-90:2*\latticeR)+(30:3*\latticeR)+(-30:2*\latticeR)$) ..
    ($(-90:2*\latticeR)+(30:3*\latticeR)+(-30:3*\latticeR)$) -- ($(-90:2*\latticeR)+(30:3*\latticeR)+(-30:4*\latticeR)$) .. controls ($(-90:2*\latticeR)+(30:3*\latticeR)+(-30:5*\latticeR)$)  .. ($(-90:2*\latticeR)+(30:4*\latticeR)+(-30:5*\latticeR)$);
}

\newcommand{\xLogicalFour}[1]{
\draw[line width=3pt, rounded corners, teal, draw opacity=0.5] ($(-90:2*\latticeR)+(-30:\latticeR)$) node[below left] {#1} -- ($(-90:2*\latticeR)+(30:\latticeR)+(-30:\latticeR)$) .. controls ($(-90:2*\latticeR)+(30:2*\latticeR)+(-30:\latticeR)$) .. ($(-90:2*\latticeR)+(30:2*\latticeR)+(-30:2*\latticeR)$) --($(-90:2*\latticeR)+(30:2*\latticeR)+(-30:3*\latticeR)$) .. controls ($(-90:2*\latticeR)+(30:2*\latticeR)+(-30:4*\latticeR)$)..
        ($(-90:2*\latticeR)+(30:3*\latticeR)+(-30:4*\latticeR)$) -- ($(-90:2*\latticeR)+(30:4*\latticeR)+(-30:4*\latticeR)$);
}

\definecolor{registerA}{HTML}{005AB5} 
\definecolor{registerB}{HTML}{B84500} 
\definecolor{registerC}{HTML}{008060} 
\definecolor{registerD}{HTML}{943BA3} 
\definecolor{registerE}{HTML}{333333} 

\newcommand{\registertail}[4]{%
  \textcolor{registerB}{#1}\,%
  \textcolor{registerC}{#2}\,%
  \textcolor{registerD}{#3}\,%
  \textcolor{registerE}{#4}%
}

\makeatletter
\newcommand{\oset}[3][0.5ex]{%
  \mathrel{\mathop{#3}\limits^{
    \vbox to #1{\kern-2\ex@
    \hbox{$\scriptstyle#2$}\vss}}}}
\makeatother

\newcommand{\registerseven}[7]{%
  \textcolor{registerA}{#1}\,%
  \registertail{#2\,#3}{#4}{#5\,#6}{#7}%
}

\newcommand{\registersix}[6]{%
  \registertail{#1\,#2}{#3}{#4\,#5}{#6}%
}

\newcommand{\register}[1]{%
  \begingroup
  \StrLen{#1}[\registerlength]%
  \ensuremath{%
    \left(
    \ifnum\registerlength=7\relax
      \registerseven#1%
    \else
      \ifnum\registerlength=6\relax
        \registersix#1%
      \else
        \PackageError{register}{Expected 6 or 7 digits}%
          {Provide a digit string without spaces.}%
      \fi
    \fi
    \right)
  }%
  \endgroup
}

%% file: sections/sec_introduction.tex
\section{Introduction}

The physical operations available on a quantum computing platform determine both how quantum error correction can be implemented and which faults it must suppress. For optically connected spin qubits, stationary spins store quantum information, while photons mediate interactions between qubits. This enables modularity and long-range interactions, fast single- and two-qubit operations, and native parity measurements. 

The spin-optical quantum computing (SPOQC) architecture~\cite{Gliniasty2024Spin, dessertaine2026enhancedfaulttolerancephotonicquantum, bourdoncle2026layersswapsbiplanarspoqc} realizes this approach using charged quantum dots as spin–photon interfaces~\cite{lodahl2015interfacing, huet2025deterministic, huet2026industry}. Single-qubit control is achieved via a combination of Larmor precession and optical manipulation~\cite{berezovsky2008picosecond, press2008complete, greilich2009ultrafast}. Optical excitation followed by photon emission generates entanglement between the confined spin and the emitted photon~\cite{appel2022entangling, coste2023high}, and interference and detection of photons from different emitters~\cite{delteil2016generation, pollet2026near} implement probabilistic operations on the spins. Two-qubit operations, such as parity measurements or controlled-Z gates, are then performed in a near-deterministic manner using a repeat-until-success (RUS) protocol~\cite{lim2005repeat, lim2006repeat}.

Floquet codes~\cite{HastingsHaah2021, HH2022Boundaries, GNM2022Benchmarking} are a natural fit for this setting. Rather than maintaining a fixed stabilizer group, they protect quantum information through a sequence of noncommuting measurements whose history supplies the error syndrome. The original honeycomb Floquet code introduced by Hastings and Haah~\cite{HastingsHaah2021} achieves this using parity checks $XX$, $YY$ and $ZZ$ on a trivalent lattice, and its performance on the SPOQC architecture was analyzed in~\cite{dessertaine2026enhancedfaulttolerancephotonicquantum}. Its Calderbank–Shor–Steane (CSS) variant~\cite{DavydovaEtAl2023, KesselringEtAl2024, paesani2023high} retains this connectivity while using only $XX$ and $ZZ$ checks. This change modifies the syndrome information available to the decoder, motivating a comparison under the noise mechanisms relevant to spin–photon interfaces.

Here, we benchmark three types of CSS honeycomb codes under several noise mechanisms: photon loss, photon distinguishability, spin decoherence, and, in some cases, emission errors arising from finite emission duration and single-qubit gate errors. 

For the Euclidean CSS honeycomb code, we obtain record thresholds of $D^\star=5.3\%$ for distinguishability and $(t_{\mathrm{RUS}}/T_2)^\star=2.9\%$ for decoherence, where $t_{\mathrm{RUS}}$ is the time allocated to a parity measurement and $T_2$ is the spin coherence time. For photon loss alone, our simulations yield a threshold estimate of $\varepsilon^\star=7.1\%$, close to the $\varepsilon^\star=7.38\%$ prediction that we obtain using a mapping to bond percolation. For all three noise mechanisms, these values exceed the corresponding benchmarks for the implementation of non-CSS honeycomb code on the SPOQC architecture~\cite{dessertaine2026enhancedfaulttolerancephotonicquantum}. When loss, distinguishability, and decoherence act together, the estimated fault-tolerant region is $65\%$ larger in volume. These improvements do not require modification of the underlying hardware. We also estimate single-error thresholds of $p_e^\star=0.76\%$ for emission errors and $p_s^\star=1.06\%$ for Hadamard gate errors. 

The measurement schedule provides an additional degree of freedom for adapting the code to optical noise. Repeating each check $n$ times produces a new schedule, denoted $X_nZ_n$, in which comparisons between successive outcomes provide additional information about measurement errors~\cite{Derks2026dynamicalcodes}. We find distinguishability thresholds of approximately $16\%$ and $25\%$ for $n=2$ and $n=3$, respectively. This improvement comes at the cost of lower loss tolerance, since each additional measurement can introduce a new erasure. To address this tradeoff, we introduce an adaptive RUS protocol that uses the heralded loss history to determine how many parity-measurement records to acquire. Our simulations show that this strategy approximately follows, and sometimes exceeds, the best fault-tolerant boundary among the fixed schedules studied.

Finally, we investigate whether these advantages can be combined with a nonzero asymptotic encoding rate. Hyperbolic Floquet codes~\cite{HiggottBreuckmann2024, Fahimniya2025faulttolerant, Sutcliffe_2025} retain weight-two checks while encoding a number of logical qubits proportional to the number of physical qubits, at the cost of logarithmic distance scaling and nonlocal connectivity. We benchmark the CSS Floquet code on $\{8,3\}$ hyperbolic tilings, whose asymptotic encoding rate is $1/8$, and find threshold estimates per logical qubit comparable to those of the Euclidean version under the same noise model. Because photonic interconnects support nonlocal interactions, these results motivate further investigation of hyperbolic encodings for hybrid spin-photon interfaces.

The remainder of this paper is organized as follows. We first present the physical primitives and noise model of the SPOQC architecture. We then review the different CSS Floquet constructions investigated here. We subsequently present and analyze the thresholds for the Euclidean CSS Floquet code, the repeated and adaptive measurement protocols, and the hyperbolic CSS Floquet code.

%% file: sections/sec_spoqc_error_model.tex
\section{Spin-Optical Quantum Computing}
\label{sec:spoqc}

In this section, we describe the noiseless primitives of the SPOQC architecture that allow universality at the physical level, and we list the different sources of noise considered in this work and their impact on these primitives.

\subsection{Noiseless physical primitives}
\label{sec:noiseless_spoqc}

We first describe the spin and photonic qubits, with an emphasis on their respective roles and how they interact. We then explain how to perform state preparation and measurements as well as single-qubit gates. Finally, we introduce the RUS gate, a quantum instrument that allows remote entanglement between quantum dots.

\subsubsection{Spin-qubits and photonic qubits}
\label{sec:spinsandphotons}

As introduced in \cite{Gliniasty2024Spin, dessertaine2026enhancedfaulttolerancephotonicquantum, bourdoncle2026layersswapsbiplanarspoqc}, the elementary modules of the SPOQC architectures are charged quantum dots placed in a weak magnetic field. Each quantum dot hosts a spin degree of freedom that serves as a computational qubit, where we define $\ketzerosp=\ket\uparrow$ and $\ketonesp=\ket\downarrow$, with $\ket{\uparrow/\downarrow}$ the eigenvectors of the operator $Z$. In the following, we refer to these qubits as spin-qubits, spins, or simply qubits if there is no ambiguity. Quantum dots can emit photons quasi-deterministically upon laser excitation, which drives them from their electron-spin ground states to the excited trion states via the transitions $ \ket{\uparrow}\rightarrow\ket{\uparrow\downarrow\Uparrow}$ and $ \ket{\downarrow}\rightarrow\ket{\downarrow\uparrow\Downarrow}$. Relaxing back to the ground state, the quantum dot emits a photon whose polarization depends on the excited transition: for the $\ket{\uparrow}\rightarrow\ket{\uparrow\downarrow\Uparrow}$ transition, a photon with right polarization is emitted $\ketzeroph=\ket{R}$, while for $ \ket{\downarrow}\rightarrow\ket{\downarrow\uparrow\Downarrow}$, a photon with left polarization is emitted $\ketoneph=\ket{L}$. The correspondence between transition and polarization generates spin-photon entanglement upon emission. For instance, from a spin in a superposition state $\ket{+}_{\mathrm{sp}}$, emission will generate a spin-photon Bell pair $(\ketzerosp \ketzeroph+\ketonesp \ketoneph)/\sqrt{2}$. In the absence of noise, the emission process is a perfect isometry and reads
\begin{equation}
    V=\ketzerosp \ketzeroph \bra{0}_{\mathrm{sp}}+\ketonesp \ketoneph\bra{1}_{\mathrm{sp}}.
    \label{eq:ideal_emission}
\end{equation}

\subsubsection{State preparation and measurement}
\label{sec:spoqc_spam}

State preparation and measurement (SPAM) leverages the spin-photon entanglement described above. It provides physical primitives for computational-basis reset and measurements from which we can reach arbitrary state reset and measurement with the appropriate basis change described in the next section. Computational-basis resets and measurements only amount to measuring the entangled photon in the $Z$ basis after emission. Indeed, from an unknown single qubit spin state $\ket{\psi}_{\mathrm{sp}}=\alpha \ketzerosp+\beta \ketonesp$, photon emission generates the state $\alpha \ketzerosp \ketzeroph + \beta \ketonesp \ketoneph$. Measurement of the photon in the $Z$ basis performs a projective measurement of the spin in the same basis. To prepare a specific computational basis state, one can then apply an $\X$ gate conditioned on both the measurement and the target state (note that this $\X$ gate need not be applied physically and can be tracked in the physical Pauli frame). Equations \eqref{eq:rusinit} and \eqref{eq:rusmz} depict the physical circuits that implement the reset and measurement of the computational basis of the spin. 

\begin{align}
\tikz[anchor properly]{
\node at (0,0) {
    \begin{quantikz}
         \lstick{$\ket{i_{sp}}$}&\qw
    \end{quantikz}
    };
}&\equiv\tikz[anchor properly]{
\node at (0,0) {
    \begin{quantikz}
         \qw &\gate[2]{V} & \gate[1]{\X^{i\oplus m}} & \qw\rstick{$\ket{i_{sp}}$}\\
         & \wireoverride{n} & \meter{}\wire[u]{c}\rstick{$m$}
    \end{quantikz}
    };
},\label{eq:rusinit}\\
\tikz[anchor properly]{
\node at (0,0) {
    \begin{quantikz}
         &\meter{} & 
    \end{quantikz}
    };
}&\equiv\tikz[anchor properly]{
\node at (0,0) {
    \begin{quantikz}
         \qw &\gate[2]{V} & \qw\rstick{$\ket{m_{sp}}$}\\
         & \wireoverride{n} &  \meter{}\rstick{$m$}
    \end{quantikz}
    };
}\label{eq:rusmz}
\end{align}

\subsubsection{Spin-control}
\label{sec:spoqc_spin_control}

Single-qubit rotations are implemented with a combination of spin precession around the axis of a fixed external magnetic field and fast Optical Spin Rotation Pulses (OSRPs)~\cite{press2008complete, berezovsky2008picosecond, greilich2009ultrafast, stockill2016quantum}. The former realizes a rotation $R_x(\theta)$ around the axis of the magnetic field (chosen to be the $x$-axis here) whose angle $\theta$ is time-dependent. The speed of rotation is governed by the Larmor frequency and is influenced by the strength of the static magnetic field. The latter realizes a fast rotation around the $z$-axis through a circularly-polarized pulse used to drive one of the two optical transitions of the spin degree of freedom. By controlling the frequency detuning and power of the pulse, the OSRP generates any phase difference between the two spin states without optically exciting the quantum dot. In particular, these rotations along the $z$-axis allow for high-fidelity $\Z$, $\mathsf{S}$ and $\mathsf{T}$ gates. Combining both rotations enables complete single-qubit spin control~\cite{hahn1950spin, press2010ultrafast}.

\subsubsection{Two-qubit entanglement through Repeat-Until-Success (RUS) operations}
\label{sec:spoqc_rus}

We can entangle two spin-qubits $a$ and $b$ together by making their emitted photons interfere in a dedicated interferometer pictured in \cite[Figure 1]{dessertaine2026enhancedfaulttolerancephotonicquantum}. This interferometer has four input modes, labeled $0$ to $3$: modes $0$ and $1$ are reserved for the photon emitted by $a$, with mode $0$ (resp. $1$) receiving $L$-polarized (resp. $R$-polarized) photons, while modes $2$ and $3$ are reserved for the photon emitted by $b$ with the same polarization-to-mode association. The interferometer then consists of two balanced beam-splitters in modes $0/1$ and $2/3$, followed by a $1\leftrightarrow3$ mode-swap, a phase $\varphi$ in mode $4$, and finally, again two balanced beam-splitters in modes $0/1$ and $2/3$. Photon Number Resolving (PNR) detectors then record the number of photons in each output mode. 

Whenever one photon is detected in the pair of modes $0/1$ and another in the pair $2/3$ (success event), they have interfered successfully, and this in turn heralds that spin-qubits have been entangled. The phase $\varphi$ determines what entangling operation is performed: when $\varphi=\pi/2$, a controlled-$\Z$ gate ($\CZ$) is applied between the spins (up to known single-qubit corrections), while, when $\varphi=0$, a $ZZ$ parity measurement of the two spins is performed. When both photons end up in the same output mode (bunching event), the interference failed. However, this does not impact the information carried by the spins: for each possible bunching event, deterministic Pauli corrections can be applied (or tracked) to recover the initial spin states. Therefore, we can try the protocol again. Repeat-until-success (RUS) operations, or RUS gates for short, therefore allow implementing $ZZ$ parity measurement or $\CZ$ gates between remote spin qubits by repeating cycles of photonic emission, routing and interference, and detection, until a successful entanglement-heralding detection event is recorded. If we allow for an infinite number of retries, entanglement is generated deterministically. 

In the following, we will only consider the RUS gate implementing the $ZZ$ parity measurement, as this is the most relevant primitive for Floquet codes. In this case, the RUS gate implements the quantum instrument
\begin{equation}
    \mzz[\rho]=\Pi_{+}\rho\Pi_{+}\otimes\left(0\right)+\Pi_{-}\rho\Pi_{-}\otimes\left(1\right),
\end{equation}
where we use $(b)$ to denote the classical bit $b$, and where $\Pi_{\pm}=(\Id\pm\Z\Z)/2$ is the projector on the $\pm1$ eigenspace of $ZZ$. The measurement bit results from an interpretation of the occupancy detected at the output of the linear optical setup: photons in modes $0$ and $2$ or $1$ and $3$ herald a projection on the $+1$ eigenspace, while photons in modes $0$ and $3$ or $1$ and $2$ herald a projection on the $-1$ eigenspace, associated with measurement bits $0$ and $1$ respectively. Details on the RUS gate in the noiseless case can be found in the Appendix \ref{ap:rus}.

\subsection{Noise model}
\label{sec:noisy_spoqc}

In this section, we describe the different sources of physical noise treated in this study and how they impact the physical primitives.

\subsubsection{Photon loss}
\label{sec:loss_spoqc}

As photons propagate through a series of optical components, they can either be transmitted or absorbed by the environment. For a component $i$, the transmission $\eta_i$ counts the average fraction of light transmitted through the component. For a series of linear components, the transmissions multiply together so that the overall setup transmits a fraction $\eta=\prod_i \eta_i$ of the light. Photon loss is simply defined as $\varepsilon=1-\eta$, i.e., the fraction of light lost in the optical setup. Photon loss affects single-qubit resets and measurements, as well as RUS gates. All relevant details on loss modeling are presented in the Appendix \ref{ap:loss}.

In the absence of loss, SPAM are deterministic processes. When photons can be lost, they have to be retried until a photon is detected. If we allow $N_{\mathrm{SPAM}}$ retries for resets and measurements, they will succeed with probability $1-\varepsilon^{N_{\mathrm{SPAM}}}$. However, with probability $\varepsilon^{N_{\mathrm{SPAM}}}$, all photons were serially lost, which is equivalent to losing the measurement record or completely mixing the spin's state in case of a reset.

For the RUS gate, loss induces three possible outcomes. If we allow $N_{\mathrm{RUS}}$ retries, then we either had a pure success in some attempt without any prior loss event, or we had a success with some prior loss event, or we did not succeed. In the first and second cases, we perform a $ZZ$ parity measurement on the spins, but in the second case, a complete dephasing channel
\begin{equation}
    \rho\to\frac{1}{2}\left(\rho+\Z\rho \Z\right)
\end{equation}
is applied on either spins~\footnote{If we want to implement the $PP$ parity measurement through the $ZZ$ measurement surrounded by basis rotation, the error introduced by loss would be a $P$ type erasure $\rho\to(\rho+\mathsf{P}\rho\mathsf{P})/2$.}. In the last case, called abort, no measurement was performed. In simulations, we approximate abort events by replacing the channel with a parity measurement whose record was discarded followed by full dephasing on either spin.

\subsubsection{Distinguishability}

The photon wave packet is predominantly shaped by the quantum-dot cavity interaction through the Purcell effect \cite{huet2026industry}. Therefore, variations in the fabrication of the quantum dots can lead to non-identical wave-packets between photons emitted by distinct spins. As photons should be perfectly indistinguishable to properly interfere, any wave-packet differences introduce errors in the system. The distinguishability between photons emitted by spins $i$ and $j$ is quantified by $D_{ij}=1-|{\braket{\xi_i}{\xi_j}}|^2$ \cite{Wein:2021ahe}, with $\ket{\xi_{k}}$ the wave-packet of the photon emitted by spin $k$. In the following, we assume for simplicity that $D_{ij}=D$ for all pairs of spins. 

Distinguishability affects the RUS gate by mixing the projections associated with a given successful event. This translates into a classical bit flip of the measurement with probability $D/2$, as described in \cite{dessertaine2026enhancedfaulttolerancephotonicquantum}; see Appendix \ref{ap:rus_disting} for details.

\subsubsection{Spin decoherence and single-qubit gate infidelities}

The spins interact with a surrounding nuclear bath. This interaction causes quantum decoherence that will affect any time-dependent quantum process. We modeled the impact of this interaction on idling spins using a pure relaxation model where spins are continuously dephased with probability $p_d(t)=(1-\exp(-t/T_2))/2$ after time $t$, with $T_2$ the spin coherence time of the system (see Appendix C of \cite{Gliniasty2024Spin} for a full derivation).

For single qubit gates whose implementation depends on the evolution of the quantum dot in the magnetic field, we simply modeled gate infidelity using a depolarizing channel with depolarizing probability $p_s$
\begin{equation}
    \rho\mapsto (1-p_s)\rho+\frac{p_s}{3}\left(\X\rho\X+\Y\rho\Y+\Z\rho\Z\right).
\end{equation}
From \cite{RafailArticle}, we see that both this channel and the idling channel provide good approximations to the noise associated with Hadamard and identity gates, respectively. These are the only single qubit gates we will encounter in this study. However, they do not capture coherent effects, but we leave this for future work.

\subsubsection{Ground state precession}

The emission operator in Equation~\eqref{eq:ideal_emission} describes an ideal process where we implicitly assume that photon emission is instantaneous. In reality, the emission takes a finite time. Because of emission time jitter, the photon emission time and, therefore, the precession of the ground state, vary. Assuming no precession on the excited state, this effect induces a bit-flip channel on the spin
\begin{equation}
    \mathcal{B}_e[\rho]=(1-p_e)\rho+p_e\X\rho\X,
\end{equation}
applied after a perfect emission $V$. Here, $p_e=\sin^2\left(\arctan\left(\omega_g/\gamma\right)/2\right)$, where $\omega_g$ is the Larmor frequency of the ground state and $\gamma$ is the decay rate of the excited states. Each spin–photon emission is associated with a bit-flip error channel. Repeated emissions during SPAM and RUS gate attempts therefore require composing this channel with itself, with one application per emission, $\mathcal{B}_e^{(n)}$. The probability of bit-flip increases as $p_{e,n}=(1-\cos^n\arctan\left(\omega_g/\gamma\right))/2$ after $n$ compositions. If SPAM or RUS gates succeed after $n$ emissions, emission errors will cause an error $\mathcal{B}_e^{(n-1)}$ before the gates and a single bit flip error $\mathcal{B}_e$ after the gate. Details about emission errors can be found in Appendix \ref{ap:emission_error}.

%% file: sections/sec_floquet_code.tex
\section{Floquet codes}
\label{sec:floquet-codes}

Floquet codes are dynamical quantum error-correcting codes specified by a
periodic measurement schedule rather than by a single time-independent
stabilizer group \cite{TMK2023Floquetifying}. If $\mathcal{M}_t$ denotes the set of commuting Pauli
checks measured at step $t$, then the measurement history determines an
instantaneous stabilizer group (ISG) $\mathcal{S}_t$ and an instantaneous
codespace $\mathcal{Q}_t$.  A valid schedule changes $\mathcal{S}_t$ while
preserving the encoded information: representatives of the logical Pauli
operators are updated as the measurements proceed, and deterministic parities
of outcomes at different times provide error syndromes. This space-time
viewpoint permits high-weight stabilizer information to be inferred using only
low-weight measurements. In this section, we review the basics for Floquet codes, presenting the most famous honeycomb Floquet code (hFC) from \cite{HastingsHaah2021} and its CSS variant (CSS-hFC) from \cite{DavydovaEtAl2023, KMT2024Anyon}. We also briefly present CSS hyperbolic Floquet codes (CSS-hypFC). 

\subsection{Honeycomb Floquet codes}
\label{subsec:honeycomb-floquet}

The honeycomb code, first introduced in \cite{HH2021Dynamically}, is the canonical example of Floquet codes. hFCs place physical qubits on the vertices of a honeycomb lattice with edges and hexagons conventionally colored red, green, and blue. The coloring is perfect; i.e. no edges incident on the same vertex can have the same color, and no edges on the boundary of an hexagon can have the same color as this hexagon. This underlying geometry is that of a standard color code \cite{KMT2024Anyon}, and therefore we define plaquette operators as 
\begin{equation}
    P_f(Q)=\prod_{v\in f}Q_v,
\end{equation}
with $f$ a given face of the lattice (an hexagon in the hFC) and $Q$ some single-qubit Pauli operator. In the following, we will refer to $P_{\textcolor{hcRed}{r}/\textcolor{hcGreen}{g}/\textcolor{hcBlue}{b}}$ as a red, green and blue face of the lattice (the specific face specified with an additional index if necessary) and identify the corresponding plaquette operator as
\begin{equation}
    P_{\color{hcRed} r}(Q):=\tikz[anchor properly]{\HexOp{r}{Q}},
\end{equation}
with green and blue plaquettes defined similarly. We also define check operators as two-qubit operators $\X\X$, $\Y\Y$ or $\Z\Z$ supported on the endpoint of the edges of the lattice. A plaquette operator can be expressed as a product of checks on its edges in several ways. For example,
\begin{align}
    P_{\color{hcRed} r}(X)&:=\tikz[anchor properly]{\HexOp{r}{X}}=\tikz[anchor properly]{
      \draw[operator edge, draw=hcGreen] (60:\operatorR) node[above] {\tiny $X$} --(120:\operatorR) node[above] {\tiny $X$};
      \draw[operator edge,draw=hcGreen] (180:\operatorR) node[left] {\tiny $X$} --(240:\operatorR) node[left] {\tiny $X$};
      \draw[operator edge,draw=hcGreen] (300:\operatorR) node[right] {\tiny $X$} --(0:\operatorR) node[right] {\tiny $X$};
      \foreach \a in {0,60,...,300}
        \fill[black] (\a:\operatorR) circle[radius=1pt];
      \node[hex pauli label] at (0,0) {};
  }=
  \tikz[anchor properly]{
        \draw[operator edge,draw=hcBlue] (0:\operatorR) node[right] {\tiny $X$} --(60:\operatorR) node[right] {\tiny $X$};
      \draw[operator edge,draw=hcBlue] (120:\operatorR) node[left] {\tiny $X$} -- (180:\operatorR) node[left] {\tiny $X$};
      \draw[operator edge,draw=hcBlue] (240:\operatorR) node[below] {\tiny $X$} -- (300:\operatorR) node[below] {\tiny $X$};
      \foreach \a in {0,60,...,300}
        \fill[black] (\a:\operatorR) circle[radius=1pt];
      \node[hex pauli label] at (0,0) {};
    }\label{eq:CSShfc_syndrome},
    \intertext{and equivalently}
    P_{\color{hcRed} r}(X)&:=\tikz[anchor properly]{\HexOp{r}{X}}=\tikz[anchor properly]{
      \draw[operator edge, draw=hcGreen] (60:\operatorR) node[above] {\tiny $Y$} --(120:\operatorR) node[above] {\tiny $Y$};
      \draw[operator edge,draw=hcGreen] (180:\operatorR) node[left] {\tiny $Y$} --(240:\operatorR) node[left] {\tiny $Y$};
      \draw[operator edge,draw=hcGreen] (300:\operatorR) node[right] {\tiny $Y$} --(0:\operatorR) node[right] {\tiny $Y$};
      \foreach \a in {0,60,...,300}
        \fill[black] (\a:\operatorR) circle[radius=1pt];
      \node[hex pauli label] at (0,0) {};
  }\times
  \tikz[anchor properly]{
        \draw[operator edge,draw=hcBlue] (0:\operatorR) node[right] {\tiny $Z$} --(60:\operatorR) node[right] {\tiny $Z$};
      \draw[operator edge,draw=hcBlue] (120:\operatorR) node[left] {\tiny $Z$} -- (180:\operatorR) node[left] {\tiny $Z$};
      \draw[operator edge,draw=hcBlue] (240:\operatorR) node[below] {\tiny $Z$} -- (300:\operatorR) node[below] {\tiny $Z$};
      \foreach \a in {0,60,...,300}
        \fill[black] (\a:\operatorR) circle[radius=1pt];
      \node[hex pauli label] at (0,0) {};
    }\label{eq:hfc_syndrome},
\end{align}
up to global phase. Similar identities can be obtained for other colors and Pauli type plaquettes. This observation is at the basis of error correction with Floquet codes: it allows us to reconstruct high-weight stabilizers, here hexagonal plaquettes of weight 6, with a product of checks, here three (Equation \eqref{eq:CSShfc_syndrome}) or six (Equation \eqref{eq:hfc_syndrome}) weight-2 checks. 

\subsubsection{Original construction}

In the original construction of the hFC from \cite{HastingsHaah2021}, the honeycomb lattice is given periodic boundary conditions and encodes two logical qubits. The measurement schedule repeats the fundamental motif 
\begin{equation}
    \cdots\rightarrow \textcolor{hcRed}{rx}\rightarrow \textcolor{hcGreen}{gy}\rightarrow \textcolor{hcBlue}{bz}\rightarrow\cdots
    \label{eq:schedule-hfc}
\end{equation}
where, at a given step, the $PP$-parity, $P\in{X,Y,Z}$, of the qubits at the endpoints of edges with color $c\in{r,g,b}$ are measured in parallel. After a few initialization rounds, the hFC settles in a steady state cycling between three ISGs \cite{HH2021Dynamically}. At any given step, the hFC implements an effective toric code on a triangular lattice; see, for example, \cite{DavydovaEtAl2023}. 

In addition to the checks that were just measured, the ISGs always contain $X$-type red, $Y$-type green, and $Z$-type blue plaquettes, which survive throughout the dynamics. The syndromes in the hFC are obtained using the identity of Equation~\eqref{eq:hfc_syndrome}, where the plaquettes are recombined using a product of six weight-2 checks measured at four different rounds of the schedule. The representatives of the logistic operators are supported on non-trivial loops $\Gamma$ of the underlying lattice. At each step, representatives of logical operators are updated so that they commute with the current and next set of checks.

\begin{figure*}[t]
\centering
\input{sections/three_part_isg_figure}
\caption{Evolution of the ISG of the CSS-hFC with the measurement schedule. At each step, $\mathcal{S}_i$ shows the content of the ISG, with check $PP$ operators represented as red, green or blue edges with $P$ labels on the endpoints (single qubit checks are red, green or blue points labeled $P$), and $P$-type plaquettes as colored hexagons with label $P$ inside. The Floquet code patch is also represented with the current measured check highlighted, along with plaquettes closing detectors (dotted) and opening detectors (hatched) at the current step. Grey dots represent skipped single-qubit measurement at the boundary. We also represent the evolution of logical operators with the magenta and teal wiggly lines. The instantaneous support of the operators can be read out from the qubits intersecting the lines at a given step.\footnote{The figure is freely adapted from \cite[Figure 56]{KMT2024Anyon} and represented here for completeness. The authors of the present paper do not claim ownership over this figure.}}
\label{fig:honeycomb-isg-cycles}
\end{figure*}
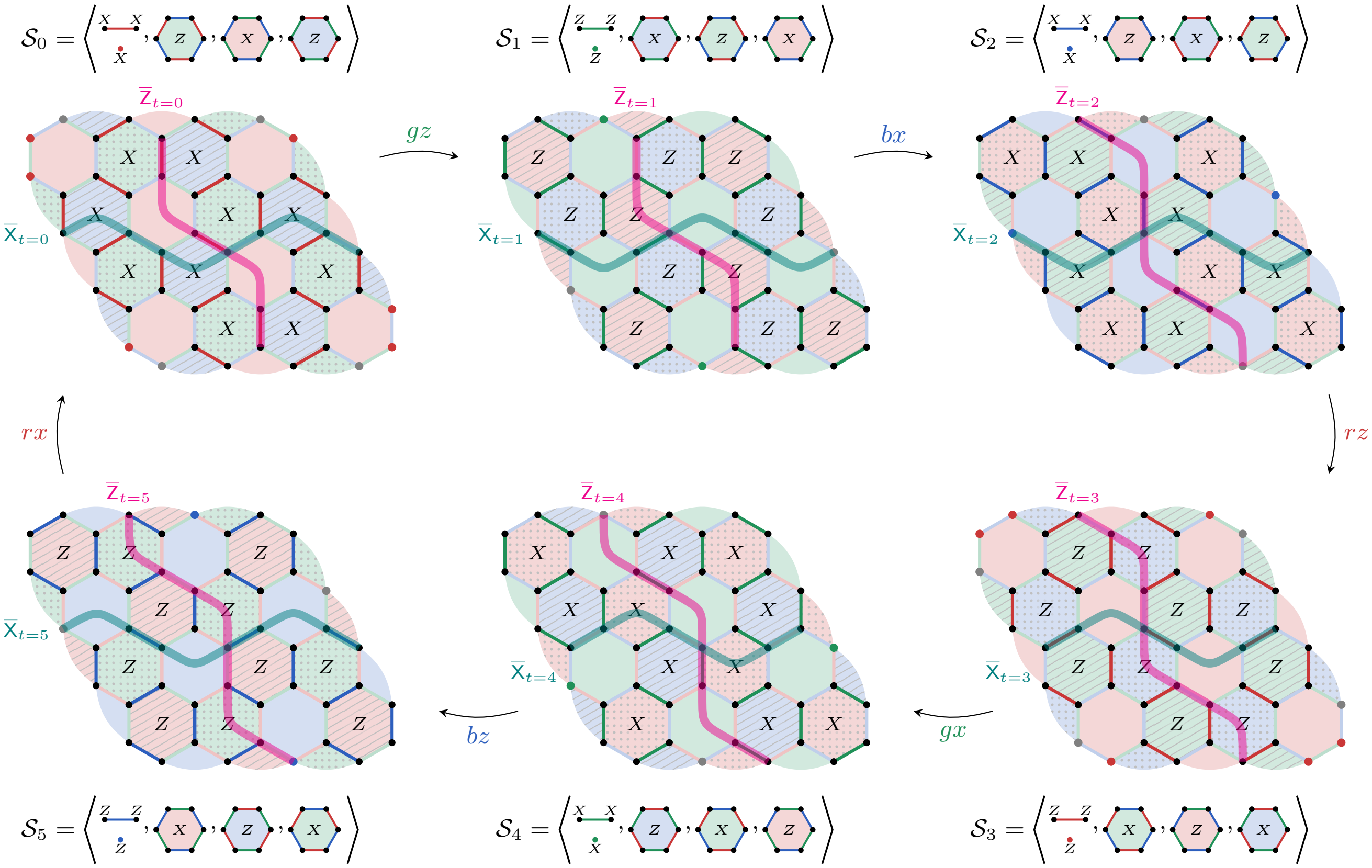

\subsubsection{CSS measurement schedule and boundaries}
\label{subsubsec:css-schedule}

The CSS-hFC \cite{DavydovaEtAl2023, KesselringEtAl2024} is defined on the same lattice as the hFC, but the measurement schedule is modified to repeat a length-six motif
\begin{equation}
    \cdots\rightarrow \textcolor{hcRed}{rx}\rightarrow \textcolor{hcGreen}{gz}\rightarrow \textcolor{hcBlue}{bx}\rightarrow \textcolor{hcRed}{rz}
    \rightarrow \textcolor{hcGreen}{gx}\rightarrow \textcolor{hcBlue}{bz}\rightarrow\cdots
    \label{eq:css-condensation-cycle}
\end{equation}
After an initialization phase, it also settles in a steady state where $\mathcal{S}_t$ cycles through six CSS ISGs depicted in Figure \ref{fig:honeycomb-isg-cycles}. In contrast to the hFC where plaquettes survive throughout the dynamics, plaquettes are destroyed every four rounds in the CSS-hFC. Syndromes are computed using Equation \eqref{eq:CSShfc_syndrome} where the measurement outcomes of plaquette operators can be inferred by recombining sets of checks measured at two distinct rounds. Figure \ref{fig:honeycomb-isg-cycles} shows what plaquettes are created or destroyed throughout the dynamics: dotted plaquettes mean that the next round check destroys it, while hatched plaquettes mean that the plaquette is now part of the ISG for the next four rounds. 

In the following, we will consider the CSS-hFC with boundaries \cite{KesselringEtAl2024}. Microscopically, the bulk two-qubit schedule is truncated at the boundary and supplemented at selected steps by single-qubit Pauli measurements (colored dots in Figure \ref{fig:honeycomb-isg-cycles}); at other steps, some boundary qubits are deliberately left unmeasured (gray dots on Figure \ref{fig:honeycomb-isg-cycles}). This ensures that, at each step of the dynamics, boundaries can be identified with rough/smooth boundaries of the underlying effective surface code. Boundary stabilizers and their detection cells may have a smaller weight than their bulk counterparts as indicated by the weight-3 operators in Figure \ref{fig:honeycomb-isg-cycles}. Finally, the CSS-hFC is matchable \cite{KMT2024Anyon}: space-like and time-like faults trigger at most two detectors. We can thus use matching based decoders like MWPM \cite{higgott2023sparse} to decode it.

\subsubsection{\texorpdfstring{$X_nZ_n$ measurement schedule}{}}
\label{sec:xnzn}

We can modify the CSS-hFC schedule by repeating the checks measured at each round $n$ times. This yields the so-called $X_nZ_n$ measurement schedule \cite{setiawan2024tailoringdynamicalcodesbiased, Derks2026dynamicalcodes}
\begin{equation}
\tikz[anchor properly]{
\node at (0,0) {
$\begin{aligned}
     \cdots\rightarrow \textcolor{hcRed}{rx}\rightarrow \cdots\rightarrow\textcolor{hcRed}{rx}\rightarrow \textcolor{hcGreen}{gz}
    \rightarrow \cdots\rightarrow \textcolor{hcGreen}{gz}&\\
    \textcolor{hcRed}{rz}\leftarrow\cdots\leftarrow\textcolor{hcRed}{rz}\leftarrow\textcolor{hcBlue}{bx}
    \leftarrow \cdots\leftarrow \textcolor{hcBlue}{bx}&\\
    \textcolor{hcGreen}{gx}\rightarrow \cdots\rightarrow\textcolor{hcGreen}{gx}\rightarrow \textcolor{hcBlue}{bz}
    \rightarrow \cdots\rightarrow \textcolor{hcBlue}{bz}&\rightarrow\cdots\\
\end{aligned}$
};
\draw[->] (2.8,0.75) to[bend left=50] (2.8,0.25);
\begin{scope}[xshift=0.1cm, yshift=-0.5cm, xscale=-1]
    \draw[->] (2.8,0.75) to[bend left=50] (2.8,0.25);
\end{scope}
}
\label{eq:css-condensation-cycle}
\end{equation}
This schedule reduces to the CSS-hFC for $n=1$, and the idea can easily be adapted to the standard measurement schedule of Equation \eqref{eq:schedule-hfc} \cite{Derks2026dynamicalcodes}. For $n\geq 2$, $X_nZ_n$ schedules support additional low space-time volume detectors owing to the comparison of consecutive check measurements. The underlying code remains matchable, provided the detectors are built correctly. For plaquette detectors, say $P_{\color{hcGreen}g}(X)$ for concreteness, we compare the product of the last measurement $k=n$ of the blue edges of the plaquettes with the first measurement $k=1$ of the red edges of the plaquettes. In general, plaquette detectors are built comparing the last repetition of the check measurements that initialize the plaquette (hatched in Figure \ref{fig:honeycomb-isg-cycles}) to the first repetition of the check measurements that end the plaquette (dotted in Figure \ref{fig:honeycomb-isg-cycles}). This construction is well summarized in \cite[Figure 19]{Derks2026dynamicalcodes}, and the matchability of the resulting spacetime code can be understood from \cite{higgott2021subsystem} in the context of toric subsystem codes. Finally, the number of repetitions of the different checks need not be the same for all checks, nor must they be the same throughout the dynamics, as long as detectors are built using the conventions described above. We will use this to devise an adaptive strategy to mitigate the effect of distinguishability on the fly; see Section \ref{sec:xnzn}.

\subsection{Hyperbolic and semi-hyperbolic Floquet codes}
\label{subsec:hyperbolic-floquet}

The principal limitation of Euclidean topological codes is their vanishing encoding rate: increasing the distance requires adding qubits to a planar patch, while the number of logical qubits remains fixed. Closed hyperbolic surfaces offer a different tradeoff. Their genus and hence the rank of their first homology group grows linearly with area. A Floquet code on a bounded-face, bounded-degree hyperbolic tiling can consequently retain weight-two checks and encode $k=\Theta(n)$ logical qubits~\cite{HiggottBreuckmann2024, FDB2024Fault, Sutcliffe_2025}. The cost is that its distance is only $d=\Theta(\log n)$ and its connectivity is non-local. The main example is the regular $\{8,3\}$ tiling, in which every face is an octagon and three faces meet at each vertex. For a compact quotient with vertex, edge and face sets $V,E$ and $F$, respectively, place one qubit at every vertex and one two-qubit check at every edge. Trivalence and octagonal faces imply a
\begin{equation}
    3|V|=2|E|,\qquad 8|F|=2|E|.
    \label{eq:incidence-833}
\end{equation}
The logical operators are supported on non-contractible homology cycles, so $k=\dim H_1=2g=|V|/8+2$, where $H_1$ is the first homology group.  With $n=|V|$, the asymptotic encoding rate is therefore
\begin{equation}
    \lim_{n\rightarrow\infty}\frac{k}{n}=\frac{1}{8}.
    \label{eq:hcf-rate}
\end{equation}

Semi-hyperbolic refinement interpolates between this finite-rate hyperbolic regime and the stronger $\sqrt{n}$-type distance scaling of a locally Euclidean code, while preserving trivalence, three-colorability, and therefore the weight-two Floquet measurement schedule \cite{HiggottBreuckmann2024, OzawaEtAl2025}. They are constructed in the following way: starting from a hyperbolic color-code tiling $T$, first take its dual $T^*$ (because $T$ is trivalent, $T^*$ is a triangulation); subdivide each triangular face into $\ell^2$ smaller triangles so that every original edge is replaced by $\ell$ edges; dualize again. For an $8.8.8$ seed, the resulting tiling contains hexagons in the fine-grained regions while retaining octagons at the locations containing curvature. If the seed hypFC has parameters $[\![n,k,d]\!]$, the refined family satisfies
\begin{equation}
    n_{\ell}=\ell^2 n,\qquad
    k_{\ell}=k,\qquad
    d_{\ell}=\Theta(\ell d),
    \label{eq:semihyperbolic-scaling}
\end{equation}
up to constants determined by the seed tiling and the chosen notion of circuit distance. The number of logical qubits is unchanged because the refinement does not change the genus.  For a fixed seed and a refinement parameter $\ell$, one therefore recovers $d_{\ell}=\Theta(\sqrt{n_{\ell}})$, but the rate decreases as $k_{\ell}/n_{\ell}=\Theta(\ell^{-2})$. Thus, refinement does not preserve the asymptotic finite rate of the unrefined hyperbolic family; rather, it trades some rate for stronger distance while retaining a potentially large constant-factor overhead advantage.

%% file: sections/three_part_isg_figure.tex

\begin{tikzpicture}[x=1cm,y=1cm]
  \UpdateISGGeometry
\begin{scope}[xshift=-8cm, yshift=2cm]

    \begin{scope}[xshift=2cm, yshift=1.5cm]
        \ISGCSSOne
    \end{scope}

    \drawAllBoundaryLattice{r}{x}

    \drawLattice{r}{x}

    \fill[hcRed] (150:\latticeR) circle[radius=1.5pt];
    \fill[hcRed] (210:\latticeR) circle[radius=1.5pt];
    \fill[hcRed] ($(-30:10*\latticeR) $) circle[radius=1.5pt];
    \fill[hcRed] ($(150:\latticeR)+(-30:10*\latticeR)+(30:\latticeR) $)circle[radius=1.5pt];
    \fill[hcRed] ($(90:\latticeR)+(30:3*\latticeR) +(-30:4*\latticeR) $)circle[radius=1.5pt];
    \fill[hcRed] ($(210:\latticeR)+(-150:3*\latticeR) +(-30:6*\latticeR) $)circle[radius=1.5pt];

    \fill[gray] (90:\latticeR) circle[radius=1.5pt];
    \fill[gray] ($(-30:2*\latticeR) +(30:4*\latticeR)$) circle[radius=1.5pt];
    \fill[gray] ($(-90:4*\latticeR) +(-30:3*\latticeR)$) circle[radius=1.5pt];
    \fill[gray] ($(-90:\latticeR) +(-30:9*\latticeR)$) circle[radius=1.5pt];

    \zLogicalZero{\scriptsize $\overline{\Z}_{t=0}$};
    \xLogicalZero{\scriptsize $\overline{\X}_{t=0}$};
    
    \begin{scope}[xshift=6cm]
        \begin{scope}[xshift=2cm, yshift=1.5cm]
            \ISGCSSTwo
        \end{scope}

        \drawAllBoundaryLattice{g}{z}
        \drawLattice{g}{z}

        \fill[hcGreen] ($(30:2*\latticeR)$) circle[radius=1.5pt];

        \fill[hcGreen] ($(-150:3*\latticeR)+(-30:8*\latticeR)$) circle[radius=1.5pt];

        \fill[gray] ($(-30:\latticeR) +(-90:3*\latticeR)$) circle[radius=1.5pt];
        \fill[gray] ($(30:2*\latticeR) +(-30:7*\latticeR)$) circle[radius=1.5pt];

        \zLogicalZero{\scriptsize $\overline{\Z}_{t=1}$};

        \xLogicalTwo{\scriptsize $\overline{\X}_{t=1}$};
    \end{scope}

    \begin{scope}[xshift=12cm]
        \begin{scope}[xshift=2cm, yshift=1.5cm]
            \ISGCSSThree
        \end{scope}

        \drawAllBoundaryLattice{b}{x}
        \drawLattice{b}{x}
        
        \fill[hcBlue] ($(-90:2*\latticeR)$) circle[radius=1.5pt];

        \fill[hcBlue] ($(-30:5*\latticeR)+(30:3*\latticeR)$) circle[radius=1.5pt];

        \fill[gray] ($(-30:\latticeR) +(30:3*\latticeR)$) circle[radius=1.5pt];
        \fill[gray] ($(-90:2*\latticeR) +(-30:7*\latticeR)$) circle[radius=1.5pt];

        \zLogicalTwo{\scriptsize $\overline{\Z}_{t=2}$}
        \xLogicalTwo{\scriptsize $\overline{\X}_{t=2}$}

    \end{scope}

    \begin{scope}[xshift=12cm, yshift=-5cm]
        \begin{scope}[xshift=2cm, yshift=-3.5cm]
            \ISGCSSFour
        \end{scope}

        \drawAllBoundaryLattice{r}{z}
        \drawLattice{r}{z}

        \fill[hcRed] (150:\latticeR) circle[radius=1.5pt];
        \fill[hcRed] (90:\latticeR) circle[radius=1.5pt];
        \fill[hcRed] ($(-30:10*\latticeR) $)circle[radius=1.5pt];
        \fill[hcRed] ($(150:\latticeR)+(-30:11*\latticeR)+(210:\latticeR)$)circle[radius=1.5pt];
        \fill[hcRed] ($(90:\latticeR)+(30:3*\latticeR) +(-30:3*\latticeR) $)circle[radius=1.5pt];
        \fill[hcRed] ($(210:\latticeR)+(-150:3*\latticeR) +(-30:7*\latticeR) $)circle[radius=1.5pt];

        \fill[gray] (210:\latticeR) circle[radius=1.5pt];
        \fill[gray] ($(-30:3*\latticeR) +(30:4*\latticeR)$) circle[radius=1.5pt];
        \fill[gray] ($(-90:4*\latticeR) +(-30:2*\latticeR)$) circle[radius=1.5pt];
        \fill[gray] ($(-90:\latticeR) +(-30:8*\latticeR)+(30:2*\latticeR)$) circle[radius=1.5pt];    

        \zLogicalTwo{\scriptsize $\overline{\Z}_{t=3}$}
        \xLogicalFour{\scriptsize $\overline{\X}_{t=3}$}
        
    \end{scope}

    \begin{scope}[xshift=6cm, yshift=-5cm]
        \begin{scope}[xshift=2cm, yshift=-3.5cm]
            \ISGCSSFive
        \end{scope}

        \drawAllBoundaryLattice{g}{x}
        \drawLattice{g}{x}

        \fill[hcGreen] ($(30:\latticeR) +(-90:4*\latticeR) $)circle[radius=1.5pt];
        \fill[hcGreen] ($(30:2*\latticeR) +(-30:7*\latticeR) $)circle[radius=1.5pt];
        \fill[gray] ($(30:2*\latticeR)$) circle[radius=1.5pt];
        \fill[gray] ($(-90:3*\latticeR) +(-30:5*\latticeR)$) circle[radius=1.5pt];

        \zLogicalFour{\scriptsize $\overline{\Z}_{t=4}$}

        \xLogicalFour{\scriptsize $\overline{\X}_{t=4}$}
    \end{scope}

    \begin{scope}[xshift=0cm, yshift=-5cm]
        \begin{scope}[xshift=2cm, yshift=-3.5cm]
            \ISGCSSSix
        \end{scope}

        \drawAllBoundaryLattice{b}{z}
        \drawLattice{b}{z}
        \fill[hcBlue] ($(30:3*\latticeR) +(-30:\latticeR) $)circle[radius=1.5pt];
        \fill[hcBlue] ($(210:2*\latticeR) +(-30:9*\latticeR) $)circle[radius=1.5pt];
        \fill[gray] ($(-90:2*\latticeR)$) circle[radius=1.5pt];
        \fill[gray] ($(30:3*\latticeR) +(-30:5*\latticeR)$) circle[radius=1.5pt];
        \zLogicalFour{\scriptsize $\overline{\Z}_{t=5}$}
        \xLogicalZero{\scriptsize $\overline{\X}_{t=5}$}
    \end{scope}
    
\end{scope}

\draw[-stealth] (-4,2) to[bend left=15] node[midway, above] {\color{hcGreen} $gz$} (-3,2) ;
\begin{scope}[xshift=6cm]
    \draw[-stealth] (-4,2) to[bend left=15] node[midway, above] {\color{hcBlue} $bx$} (-3,2) ;
\end{scope}

\begin{scope}[xshift=6.75cm, yshift=-7cm]
    \draw[-stealth] (-3,2) to[bend left=15] node[midway, below] {\color{hcGreen} $gx$} (-4,2);
\end{scope}

\begin{scope}[xshift=0.75cm, yshift=-7cm]
    \draw[-stealth] (-3,2) to[bend left=15] node[midway, below] {\color{hcBlue} $bz$} (-4,2);
\end{scope}

\draw[-stealth] (-8,-2) to[bend left=15] node[midway, left] {\color{hcRed} $rx$} (-8,-1);

\begin{scope}[xshift=15cm]
    \draw[-stealth] (-7,-1) to[bend left=15] node[midway, right] {\color{hcRed} $rz$} (-7,-2);
\end{scope}

\begin{scope}[xshift=0cm, yshift=2cm]
\end{scope}

\pgfresetboundingbox
\path[use as bounding box]
  (-9.5,-7.5) rectangle (8.5,3.7);
\end{tikzpicture}

%% file: sections/sec_results.tex
\section{CSS honeycomb and hyperbolic Floquet codes in the SPOQC architecture}

In this section, we investigate the performance of the CSS-hFC and CSS-hypFC on the SPOQC architecture through numerical simulations. We also introduce an adaptive method to mitigate distinguishability using real-time information from loss events.

\subsection{Simulations highlights}

We sampled all circuits using Stim \cite{gidney2021stim} and a proprietary overlay to handle heralded errors (additional details on simulations can be found in the Appendix \ref{ap:simulations}). Since all codes considered in this study are matchable, all circuits were decoded using MWPM \cite{higgott2023sparse}. The simulations reported in the main text all use a maximum of $N_{RUS}=10$ attempts for the RUS gates, and $N_{SPAM}=10$ attempts for the single-qubit resets and measurements. We assume that for a layer of RUS/SPAM gates running in parallel, we wait $N_{RUS}$/$N_{SPAM}$ timesteps before going to the next operations, although all gates might have finished before. This assumption is a worst case scenario but, as the codes grow, we almost surely reach the cap of attempts for a layer.

\begin{table}
  \centering
  \caption{Single-mechanism threshold estimates in percent. The thresholds for CSS-hypFC are per logical qubit. $-$ denotes not simulated entries.}
  \label{tab:individual-thresholds}
  \footnotesize
  \setlength{\tabcolsep}{2pt}
  \begin{ruledtabular}
    \begin{tabular}{cccc}
      Error mechanism
        & \shortstack{CSS-hFC\\(this work)}
        & \shortstack{$\{8,3\}$ CSS-hypFC\\(this work)}
        & hFC~\cite{dessertaine2026enhancedfaulttolerancephotonicquantum} \\
      \colrule
      Photon loss $\varepsilon$
        & $\bigl(7.07^{+0.03}_{-0.02}\bigr)\%$
        & $\bigl(5.6^{+0.2}_{-0.1}\bigr)\%$
        & $6.34\%$ \\
      Distinguishability $D$
        & $\bigl(5.34^{+0.02}_{-0.03}\bigr)\%$
        & $\bigl(4.69^{+0.01}_{-0.01}\bigr)\%$
        & $2.35\%$ \\
      Decoherence $t_{\mathrm{RUS}}/T_2$
        & $\bigl(2.88^{+0.02}_{-0.01}\bigr)\%$
        & $\bigl(2.49^{+0.01}_{-0.01}\bigr)\%$
        & $2.31\%$ \\
      Emission error $p_e$
        & $\bigl(0.755^{+0.012}_{-0.007}\bigr)\%$
        & $\bigl(0.602^{+0.002}_{-0.002}\bigr)\%$
        & --- \\
      $\mathsf{H}$ gate error $p_s$
        & $\bigl(1.062^{+0.004}_{-0.005}\bigr)\%$
        & $\bigl(0.95^{+0.03}_{-0.02}\bigr)\%$
        & --- \\
    \end{tabular}
  \end{ruledtabular}
\end{table}

\subsection{Planar CSS-hFC}

\begin{figure*}
    \centering
    \includegraphics[width=\textwidth]{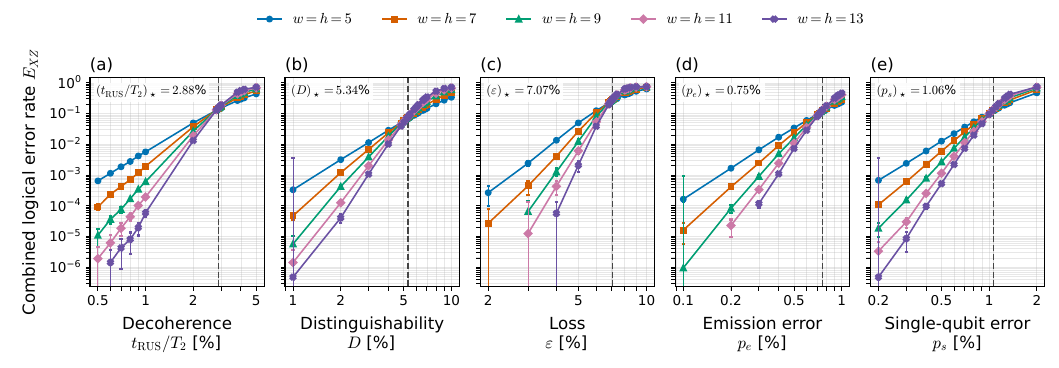}
    \caption{Combined Logical Error Rate $E_{\X\Z}=1-(1-E_{\X})(1-E_{\Z})$ for $\X$ and $\Z$ memory experiments for CSS-hFC code patches with as a function of error parameters: $(a)$ decoherence $t_{RUS}/T_2$, $(b)$ distinguishability, $(c)$ photon loss, $(d)$ emission errors and $(e)$ $\mathsf{H}$ gate error. Code patches are symmetric with $w=h$ number of hexagons per row and column and $4w$ number of rounds.}
    \label{fig:css-hfc-thresholds}
\end{figure*}

We simulate CSS-hFC patches of size $w\times h$, with $w$ the number of hexagons per row and $h$ the number of hexagons per column in the patch (for example, the patch in Figure \ref{fig:honeycomb-isg-cycles} is of size $4\times 4$). As distance depends on the error model \cite{Derks2026dynamicalcodes} and as we simulate subsets of errors of the SPOQC architecture to benchmark CSS-hFC, we do not use a notion of distance, but rather simulate patches with growing $w=h$ with $4w$ rounds, where the number of rounds denotes the number of measurement schedule steps performed before the final readout. The thresholds are finite-size estimations of the asymptotic threshold value for these codes and error models. They are computed by numerical simulation of the combined logical error rate $E_{\X\Z}=1-(1-E_\X)(1-E_\Z)$ of both the $\X$ and $\Z$ memory experiments\footnote{The results showed non-statistically relevant differences between both memories.}. $\X$ memory experiments start with the $rx$ checks, while $\Z$ memory experiments start with the $gz$ checks. The logical error rate refers to the entire experiment. These finite-size threshold estimations can be influenced slightly by the specific scaling between width, height, and round number.

\subsubsection{Thresholds for single error mechanisms}

In Figure \ref{fig:css-hfc-thresholds}, we plot the logical error rates of the CSS-hFC of increasing size as a function of the different error parameters that we consider in this paper. The different thresholds are reported in Table \ref{tab:individual-thresholds} in the column labeled CSS-hFC. We also report the thresholds of the hFC from \cite{dessertaine2026enhancedfaulttolerancephotonicquantum} when available for comparison.

\paragraph{Photon loss} The threshold value for photon loss can be directly deduced from percolation theory. Assuming infinite trials for the RUS gate, the probability that the system suffers loss throughout the process and that an erasure is therefore introduced after the measurement is $p_{era}=2(1-(1-\varepsilon)^2)/(2-(1-\varepsilon)^2)$. When considering a $ZZ$ measurement, a $Z$ type erasure can be introduced on either of the qubits. This is a space-like error with known position that triggers exactly two detectors (in the bulk of the code): the ones associated to $X$-type plaquettes and sharing the space-like edge. From a decoding graph perspective, loss therefore erases the edge of the decoding graph linking these detectors. If the erased edges of the graph contain a non-trivial cycle, then we have a logical erasure such that the decoder will fail its recovery with probability $1/2$. Therefore, logical failure reduces to a \emph{bond percolation} problem where each edge of the decoding graph can be erased with probability $p_{era}$. Note that, due to the CSS structure of the CSS-hFC, the $X$-type and $Z$-type decoding graphs are split into disjoint graphs and make the logical $X$ and $Z$ erasure problems independent. Finally, each detector is linked to 6 others in the relevant decoding subgraph for erasures: $3$ that closed two rounds before and $3$ that opened two rounds after (see \cite[Figure 49 and 50]{KMT2024Anyon} on the space-like links between plaquettes of $X$ or $Z$-type after checks of opposite types). This creates a simple-cubic network whose bond percolation threshold is $p_c^{bond}=0.2488$ \cite{bond-percolation} such that the associated loss threshold is $\varepsilon_{CSS-hFC}^{\star}=7.38\%$, which corresponds to the value reported in~\cite{chan2024tailoring}. From Figure \ref{fig:css-hfc-thresholds}-$(c)$ we read an estimated threshold $\varepsilon_{CSS-hFC}^\star\approx7.07\%$ where the difference can be explained by the necessarily limited number of attempts of RUS and SPAM gates in a realistic setting, in a similar way as \cite[Figure 9]{dessertaine2026enhancedfaulttolerancephotonicquantum} where the number of attempts affects the size of the fault-tolerant region of the codes. The value of $\varepsilon_{CSS-hFC}^{\star}=7.07\%$ is in any case higher than the threshold reported for the hFC in \cite{dessertaine2026enhancedfaulttolerancephotonicquantum}. There, the planar hFC is benchmarked using the modified measurement schedule
\begin{equation}
    \cdots\rightarrow \textcolor{hcRed}{rx}\rightarrow \textcolor{hcGreen}{gy}\rightarrow \textcolor{hcBlue}{bz}\rightarrow \textcolor{hcRed}{rx}
    \rightarrow \textcolor{hcBlue}{bz}\rightarrow \textcolor{hcGreen}{gy}\rightarrow\cdots
    \label{eq:gindney-condensation-cycle}
\end{equation}
from \cite{GNM2022Benchmarking} to accommodate the boundaries in a square planar patch. This change in the schedule affects the properties of the underlying decoding graph and can explain the drop in threshold. With the standard schedule of Equation \eqref{eq:schedule-hfc}, the erasure-decoding graph would have been a simple-cubic one and the erasure threshold the same as for the CSS-hFC.

\paragraph{Distinguishability} We report a threshold of $D_{CSS-hFC}^\star\approx5.34\%$ which is more than a two-fold increase compared to the value of hFC of \cite{dessertaine2026enhancedfaulttolerancephotonicquantum}. This increase can be understood from the point of view of detectors' weight. For a detector that combines weight-2 measurements $k$, assuming that each measurement record can be independently flipped with probability $p$, the probability that the detector is triggered is $\sim kp$ at first order in $p$. Since the CSS-hFC, detectors combine 6 weight two measurements while the hFC combines 12, we can expect a two-fold increase in the tolerance to measurement errors and therefore distinguishability for the CSS-hFC. The remaining discrepancy could be attributed to the difference in the decoding problem when comparing the two codes: in the hFC, measurement errors, and therefore distinguishability give rise to undecomposable hyperedges in the decoding problem. This can be easily seen using Equation \eqref{eq:hfc_syndrome}: any edge is involved in 4 detectors. 
Using fictitious low-strength depolarizing noise to decompose the hyperedges and decode using MWPM \cite{higgott2023sparse}, a threshold around $D\approx 2.8\%$ is found in \cite{dessertaine2026enhancedfaulttolerancephotonicquantum} which is closer to half the value reported here.

This threshold increase compared to previous benchmarks \cite{dessertaine2026enhancedfaulttolerancephotonicquantum, Gliniasty2024Spin} goes in the direction of recent exceptional hardware advances. In \cite{huet2026industry}, the authors experimentally demonstrate a pairwise distinguishability between emitters of $D\approx 12\%$ and expect a decrease of pairwise distinguishability down to $2\%$. These new results place the fault-tolerant regime within reasonable reach.

\paragraph{Decoherence} We report a threshold of $(t_{RUS}/T_2)^\star_{CSS-hFC}\approx 2.88\%$ which is a slight increase compared to hFC \cite{dessertaine2026enhancedfaulttolerancephotonicquantum}. With a RUS cycle time around 12 ns \cite{maring2024versatile, huet2025deterministic, huet2026industry} and $N_{RUS}=10$ cycle repetitions (such that $t_{RUS}=120$ ns), this threshold translates into $T_2\approx4.1\mu s$. In a hole quantum dot, the interaction with the surrounding nuclear bath limits the coherence time to $\sim 20ns$. With CPMG-like dynamical decoupling using universal sequences of detuned OSRPs, it was shown that the coherence time of the hole quantum dot could be increased to $1.94\mu s$ \cite{huet2026industry}, which brings the quantum dot devices closer to the fault-tolerant regime. Furthermore, spins that maintain coherence up to $100\mu s$ have already been demonstrated with electron quantum dots \cite{zaporski2023ideal}. Non universal OSRPs sequences designed for specific gates could potentially yield even greater gains on the coherence time. One caveat is that the model for decoherence used in this work does not capture the rich physics behind dynamical decoupling. We leave this to future work.

\paragraph{Emission errors} We report a threshold $(p_{e})_{CSS-hFC}^\star=0.76\%$ for emission errors. The simulations take into account the composition of the emission error channel due to multiple repeats of the RUS gate or SPAM. The emission error depends on the lifetime of the excited states of the quantum dot $\gamma$ and the Larmor frequency of the ground state $\omega_g$ through $p_e=\sin^2\left(\arctan(\omega_g/\gamma)/2\right)$. The average rotation $\omega_g/\gamma$ experienced by the spin during emission can be further expressed using experimentally measurable parameters as $\omega_g/\gamma=g\mu_BBT_1/\hbar$. From \cite[Table I in Supplemental]{huet2025deterministic}, we get for a negatively charged quantum dot, $g\approx0.6$, $T_1=200 ps$ at $B=60 mT$, which gives $p_e=7.6\%$. However, positively charged quantum dots, which host hole pseudo-spins used in \cite{huet2026industry} have parameters $g\approx0.12$, $T_1=120 ps$ at $B=150 mT$ (see \cite[Supplemental]{huet2026industry}) bringing the emission error parameter down do $p_e=0.9\%$, much closer to threshold.

\paragraph{\texorpdfstring{$\mathsf{H}$ gate infidelity}{}} We report a threshold of $(p_{s})_{CSS-hFC}^\star=1.06\%$ for single qubit gate errors. For CSS-hFC, the only single qubit gates required are Hadamard gates $\mathsf{H}$ to perform basis changes. In \cite{zaporski2023ideal}, single-qubit gate infidelities up to $99.3\%$ have already been demonstrated. However, the simple depolarizing model used to simulate single-qubit gate errors does not capture the physics behind the implementation of spin control, although \cite{RafailArticle} shows that, neglecting coherent effects, depolarizing noise is a good approximation of the Hadamard gate error. More careful modeling is needed to draw lasting conclusions about the tolerance to single-qubit gate errors.

\subsubsection{Multi-error threshold surfaces}

\begin{figure}
    \centering
    \includegraphics[width=\columnwidth]{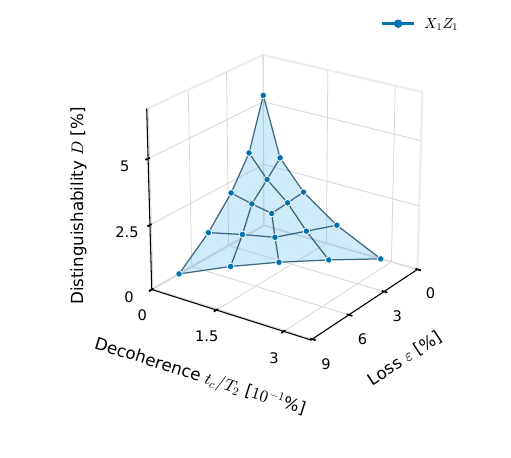}
    \caption{Fault-tolerance surface of the planar CSS-hFC in the loss, decoherence, distinguishability space. The decoherence is measured in terms of the ratio between the cycle time of the RUS gate $t_c$ and the coherence time $T_2$. To compare with data from Figure \ref{fig:css-hfc-thresholds}, we have $t_{RUS}=N_{RUS}t_c$, with $N_{RUS}=10$ here. The points on the surface are thresholds simulated for an error model where the value of physical error parameter are scaled along the corresponding vector line (see \cite[Appendix C.2]{dessertaine2026enhancedfaulttolerancephotonicquantum} for details). After simulating the thresholds on each individual axes, the next points are chosen as the barycenter, and the middle of each segment joining individual threshold points. These four new points define three polygons that are further tesselated using the same method. The space below the blue surface corresponds to the fault-tolerant region of the hFC in the loss, decoherence, distinguishability space, whose approximated volume $\text{Vol}=8.83\times10^{-7}$ (with respect to the unit cube) yields a $1.65\times$ increase compared with the volume of \cite[Figure 7]{dessertaine2026enhancedfaulttolerancephotonicquantum}.}
    \label{fig:3d_surface}
\end{figure}

In Figure \ref{fig:3d_surface} we plot the fault-tolerance surface of the planar CSS-hFC in the loss, decoherence and distinguishability space. This surface is made of thresholds points obtained by scaling up noise along vector lines in this three-error space~\footnote{These thresholds were computed using the logical error rate of the $\Z$ memory experiments only to reduce computational needs.}. Below this surface, increasing the size of the encoding yields better protection of logical information. The CSS-hFC's fault-tolerant region is $1.65\times$ larger and completely contains the fault-tolerant region of the planar hFC simulated in \cite[Figure 7]{dessertaine2026enhancedfaulttolerancephotonicquantum}. In this three-error space, the planar CSS-hFC therefore has better fault-tolerance than the planar hFC equipped with the schedule of \cite{GNM2022Benchmarking}.

\subsection{\texorpdfstring{Planar $X_nZ_n$ CSS-hFC}{}}

In Section \ref{sec:xnzn}, we introduced the $X_nZ_n$ measurement schedule in which the check measurements are repeated $n$ times. We simulated these codes, focusing on loss and distinguishability to highlight an interesting trade-off. The circuits simulated are still based on symmetric code patches $w=h$ with $4nw$ rounds. The simulations of the $X_nZ_n$ schedules assume that each repetition of the parity measurements is assigned $N_{RUS}=10$ trials to succeed. We also repeat single qubit measurements at the boundary. 

We also present an adaptive method that tries to recover the impressive performances of the $X_nZ_n$ measurement schedule in terms of distinguishability while maintaining the performance against loss of the $X_1Z_1$ schedule. 

\subsubsection{\texorpdfstring{Performances of the $X_nZ_n$ schedules}{}}

\begin{figure}[b]
    \centering
    \includegraphics[width=\columnwidth]{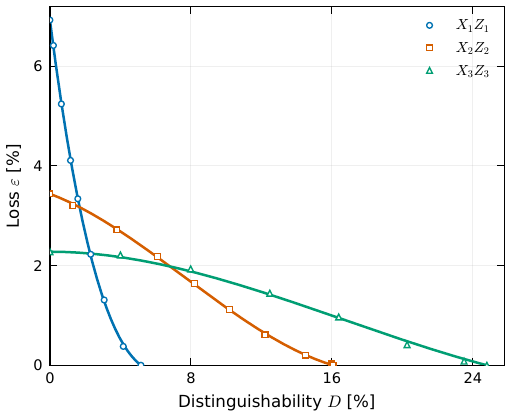}
    \caption{Fault-tolerance curves in the distinguishability, loss plane for the CSS-hFC (which is equivalent to the $X_1Z_1$, $X_2Z_2$, $X_3Z_3$ measurement schedules. We see the tradeoff between loss and distinguishability. Although $X_nZ_n,n\,\geq2$ measurement schedules have a larger overall fault-tolerant region compared to the CSS-hFC, it is much more difficult to reach it experimentally because of their low maximum loss tolerance.}
    \label{fig:xnxn_loss_disting}
\end{figure}

As $n$ increases, the family of $X_nZ_n$ measurement schedules becomes increasingly robust to distinguishability errors, but less robust to loss. This can be seen in Figure \ref{fig:xnxn_loss_disting}, where we plot the threshold curves (equivalent of the threshold surface of Figure \ref{fig:3d_surface} in a two-dimensional error-space) in the space (distinguishability, loss).

\paragraph{Photon loss} When it comes to loss, repeating the check measurements can only increase the probability that an erasure is introduced in the system. In the absence of measurement errors, each measurement yields the same record. Since loss creates erasures of the same type as the parity measurement that generates them (see Section \ref{sec:spoqc}), the detectors created by two consecutive measurements cannot detect them and therefore are never violated. The standard CSS-hFC detectors are thus the only ones involved in erasure detection for the $X_nZ_n$ schedule. As depicted in the circuit equivalences
\begin{equation}
\label{eq:era_xnzn}
    \tikz[anchor properly]{
    \draw (0,0) -- (2.5,0);
    \draw (0,-0.5) -- (2.5,-0.5);
    \draw[fill=white] (0.225, -0.65) rectangle (0.525, 0.15);
    \node[draw=black, circle, fill=red, inner sep= 1.5pt, thick] (e) at (0.75,0) {};
    \node[anchor=center, align=center] at (0.375, 0) {\footnotesize $\Z$};
    \node[anchor=center, align=center] at (0.375, -0.5) {\small $\Z$};
    \begin{scope}[xshift=0.75cm]
        \draw[fill=white] (0.225, -0.65) rectangle (0.525, 0.15);
        \node[anchor=center, align=center] at (0.375, 0) {\footnotesize $\Z$};
        \node[anchor=center, align=center] at (0.375, -0.5) {\small $\Z$};
        \node[draw=black, circle, fill=red, inner sep= 1.5pt, thick] at (0.75,0) {};
    \end{scope}
    \begin{scope}[xshift=1.5cm]
        \draw[fill=white] (0.225, -0.65) rectangle (0.525, 0.15);
        \node[anchor=center, align=center] at (0.375, 0) {\footnotesize $\Z$};
        \node[anchor=center, align=center] at (0.375, -0.5) {\small $\Z$};
        \node[draw=black, circle, fill=red, inner sep= 1.5pt, thick] at (0.75,0) {};
    \end{scope}
    }\sim
    \tikz[anchor properly]{\draw (0,0) -- (2.5,0);
    \draw (0,-0.5) -- (2.5,-0.5);
    \draw[fill=white] (0.225, -0.65) rectangle (0.525, 0.15);
    \node[draw=black, circle, fill=red, inner sep= 1.5pt, thick] at (1.75,0) {};
    \node[draw=black, circle, fill=red, inner sep= 1.5pt, thick] at (2,0) {};
    \node[draw=black, circle, fill=red, inner sep= 1.5pt, thick] at (2.25,0) {};
    \node[anchor=center, align=center] at (0.375, 0) {\footnotesize $\Z$};
    \node[anchor=center, align=center] at (0.375, -0.5) {\small $\Z$};
    \begin{scope}[xshift=0.5cm]
        \draw[fill=white] (0.225, -0.65) rectangle (0.525, 0.15);
        \node[anchor=center, align=center] at (0.375, 0) {\footnotesize $\Z$};
        \node[anchor=center, align=center] at (0.375, -0.5) {\small $\Z$};
    \end{scope}
    \begin{scope}[xshift=1cm]
        \draw[fill=white] (0.225, -0.65) rectangle (0.525, 0.15);
        \node[anchor=center, align=center] at (0.375, 0) {\footnotesize $\Z$};
        \node[anchor=center, align=center] at (0.375, -0.5) {\small $\Z$};
    \end{scope}
    }\sim
    \tikz[anchor properly]{\draw (0,0) -- (1.5,0);
    \draw (0,-0.5) -- (1.5,-0.5);
    \draw[fill=white] (0.225, -0.65) rectangle (0.525, 0.15);
    \node[draw=black, circle, fill=red, inner sep= 1.5pt, thick] at (0.75,0) {};
    \node[draw=black, circle, fill=red, inner sep= 1.5pt, thick] at (1,0) {};
    \node[draw=black, circle, fill=red, inner sep= 1.5pt, thick] at (1.25,0) {};
    \node[anchor=center, align=center] at (0.375, 0) {\footnotesize $\Z$};
    \node[anchor=center, align=center] at (0.375, -0.5) {\small $\Z$};
    },
\end{equation}
any check repetition can introduce an erasure with probability $p_{era}$, such that after $n$ repetitions, we get an erasure with probability $p_{era,n}=1-(1-p_{era})^n$ after $n$ checks. Inverting this relationship and plugging the bond percolation threshold value for $p_{era,n}$ yields the erasure thresholds of $X_n Z_n$ that yield the following loss thresholds
\begin{equation}
        \varepsilon_{X_2Z_2}^\star=3.63\%,\quad
        \varepsilon_{X_3Z_3}^\star=2.41\%,\\
\end{equation}
that can be read in Figure \ref{fig:xnxn_loss_disting}.

\paragraph{Distinguishability} On the other hand, distinguishability tolerance benefits from repeating measurements, and we observe in Figure \ref{fig:xnxn_loss_disting} distinguishability thresholds reaching 
\begin{equation}
        D_{X_2Z_2}^\star\approx16\%,\quad
        D_{X_3Z_3}^\star\approx25\%.
\end{equation}
Distinguishability acts as a flip of the classical measurement record with probability $q=D/2$. The detectors comparing two subsequent measurements can be triggered by such record flips. Repeating the measurement therefore acts as a classical repetition code which can effectively decrease the flip probability to an effective value
\begin{equation}
    q_{n}=\sum_{j>n/2}\binom{n}{j}q^j(1-q)^{n-j}+\frac{1}{2}\mathds{1}_{2|n}q^{n/2}(1-q)^{n/2},
\end{equation}
obtained from a simple majority vote, with the second term corresponding to a random record assignment when no majority is reached. Whenever $q\leq0.5$, we have $q_n\leq q_1$ for all $n$, which means that the effective distinguishability is lower as we repeat the measurements, but we also have $q_2=q_1=q$ (and for that matter $q_{2m}=q_{2m-1}$), which means that, from the interpretation of the repetition code alone, $X_2Z_2$ should not yield any improvement over the distinguishability threshold of CSS-hFC. In practice, $X_nZ_n$ schedules do not replace edge measurements with a majority vote decision bit. Taking $X_2Z_2$ as an example, the probability that the common record is wrong when both measurements agree is $q^2/(q^2+(1-q)^2)$, which, at $D=D_{CSS-hFC}^{\star}$, for example, gives a chance $0.08\%$. Therefore, agreeing records supply very strong evidence to the decoder that the underlying bit was not flipped. When record disagree, with probability $2q(1-q)$, the underlying bits cannot be decided, but the uncertainty is known by the decoder, which has access to both bits and may therefore resolve it using other syndrome constraints. In general, when decoding $X_nZ_n$ codes, the decoder has access not only to a majority vote bit but also to its reliability along with positions of local bit uncertainties. This supplies much more information and can therefore account for the better performances of these codes.

We also see from Figure \ref{fig:xnxn_loss_disting} that, as $n$ increases, the fault-tolerance region becomes flatter and flatter close to low distinguishability values. Since distinguishability is increasingly better handled by the $X_nZ_n$ family, its effect no longer piles up with other errors, and their individual thresholds can be closely maintained for an increasingly larger range of distinguishability values.

\paragraph{\texorpdfstring{Decoherence and $\mathsf{H}$ gate error}{}} We can extrapolate the decoherence threshold for the $X_nZ_n$ family. With $n$ repetitions of measurements and $N_{RUS}=10$ trials per repetition, the $n$ measurement takes $n t_{RUS}$ to complete. Since decoherence errors are dephasing errors, they will not be detected by the additional detectors of the $X_nZ_n$. Therefore, the decoding problem of $X_nZ_n$ under decoherence is the same as $X_1Z_1$ with reweighted edges to account for $t_{RUS}\to n t_{RUS}$, which translates into reduced decoherence thresholds for the $X_nZ_n$ family $(t_{RUS}/T_2)_{X_nZ_n}^{\star}=(t_{RUS}/T_2)_{CSS-hFC}^{\star}/n$. 

The $X_nZ_n$ schedule does not require an additional basis change and should therefore be fairly identical to the $\mathsf{H}$ gate errors as the CSS-hFC.

\paragraph{Emission errors} Finally, the $X_nZ_n$ family will be affected by the newly introduced emission errors. However, in the current model for emission errors, we could devise a decoding strategy that minimizes their impact. One block of repeated check measurements consists of first, composed bit-flips on both qubits of the check $\mathcal{B}_{e,a}^{(k_1-1)}\otimes\mathcal{B}_{e,b}^{(k_1-1)}$, then the first instance of the check followed by new bit-flips $\mathcal{B}_{e,a}^{(k_2)}\otimes\mathcal{B}_{e,b}^{(k_2)}$, itself followed by the second instance of the check, so on and so forth, with all $k_i$ random variables, and where a final bit flip $\mathcal{B}_{e,a}\otimes\mathcal{B}_{e,b}$ is applied after the last measurement. For $i\geq 2$, errors $\mathcal{B}_{e,a}^{(k_i)}\otimes\mathcal{B}_{e,b}^{(k_i)}$ fall into the detection regions of two consecutive checks. The detector is triggered by one-qubit $\X$ terms from this error channel. Upon triggering detector $D_i$ between check instance $i$ and $i+1$, we could choose to track a correction $\X_a$. This would turn the physical bitflip channel $\mathcal{B}_{e,a}^{(k_i)}\otimes\mathcal{B}_{e,b}^{(k_i)}$ into a conditional channel
\begin{equation}
    \begin{aligned}
        &\left[(1-p_{e,k_i})^2\Id+p_{e,k_i}^2\X_a\X_b\right]\otimes (D_i=0) \\
        &+ 2p_{e,k_i}(1-p_{e,k_i})\frac{\Id+\X_a\X_b}{2}\otimes (D_i=1),
    \end{aligned}
    \label{eq:effective_channel_emission_error_xnzn}
\end{equation}
where $\X_a\X_b$ is the logical operator $\X$ of the effective qubit created by the measurement of the check. Therefore, when detectors are triggered, a single qubit fault is converted into an effective $\X$ erasure. We can apply such correction for each detecting region $D_i$, commute the effective channels after the last measurement block, and get a composed channel consisting of the same form of Eq. \eqref{eq:effective_channel_emission_error_xnzn}: flagged biased effective $\X$ erasure whenever no repetition code detector fires, and flagged unbiased effective $\X$ erasure when at least one detector fires. Retaining the uncertainty flag in the outer decoding should therefore help reduce the effect of the additional emission errors.

\subsubsection{\texorpdfstring{Adaptive RUS protocol}{}}

\begin{figure}[b]
    \centering
    \includegraphics[width=\columnwidth]{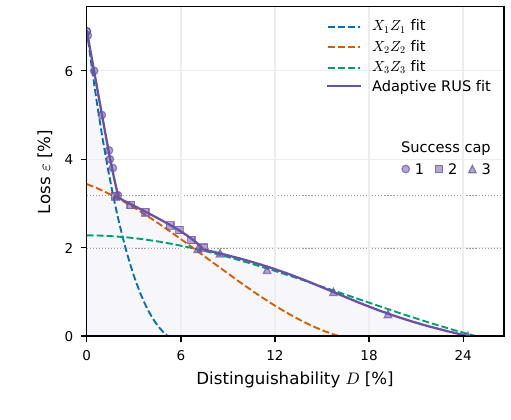}
    \caption{Simulated fault-tolerant region of the adaptive RUS protocol. The data points correspond to simulated values and the solid lines to a fits. Data points' shapes carry the information of the success cap used in simulation and dotted gray line show the exact loss values where the cap policy changes. Dashed lines correspond to the fitted fault-tolerant curves for the $X_nZ_n$ measurement schedules.}
    \label{fig:adaptive_rus_protocol}
\end{figure}

If we continued to repeat the RUS protocol after a success, the number of successes $S$ would follow a binomial distribution where $\mathbb{E}[S]=p_sN_{RUS}$, with $p_s=(1-\varepsilon^2)/2$ the success probability of a single RUS cycle. Around the loss threshold for CSS-hFC, $p_s\approx0.43$, which means that, on average, we would get a little more than 4 successes in $N_{RUS}=10$ attempts. Running the CSS-hFC with an uncapped RUS protocol, we would therefore see many repeated measurements for a given check. Following the intuitions gathered from the $X_nZ_n$ analysis of the previous paragraph, we would therefore naturally mitigate distinguishability at the cost of introducing more erasures.

The adaptive RUS protocol we propose in this section tries to leverage the natural tendency to generate more than a single success when retrying RUS cycles, while keeping erasures and decoherence in check. Consider $\varepsilon_n$ the loss value at the intersection point between the fault-tolerant curves for the $X_nZ_n$ and $X_{n+1}Z_{n+1}$ schedules, which we can read off the fits in Figure \ref{fig:xnxn_loss_disting}. We modify the RUS protocol so that, for $\varepsilon\in [\varepsilon_n,\varepsilon_{n+1}[,$
\begin{itemize}
    \item[$(a)$] if there has not been any loss event, we cap the number of successes $S$ to $n$ in the limit of $N_{RUS}$ trials, 
    \item[$(b)$] if there have been loss events before the $S=n$ cap, then we uncap the number of successes, i.e. we keep retrying the RUS protocol run until the $N_{RUS}$ trials are exhausted.
\end{itemize}
Condition $(a)$ ensures that we stay within the fault-tolerance region of the $X_nZ_n$ because we do not run any additional cycles that would introduce more erasures than the schedule can handle. Condition $(b)$ stems from a simple observation: conditionally on successfully performing the $ZZ$ parity measurement, the impact of all loss histories before success collapses onto an erasure of the $[[2,1,2]]$ effective qubit defined after the measurement (see \cite{dessertaine2026enhancedfaulttolerancephotonicquantum} or Appendix \ref{ap:rus_photon_loss}). After a loss event, the impact of the loss is therefore maxed out and any subsequent loss event does not affect the system any further. This allows us to continue trying the cycle without degrading the quantum state. Finally, since we remain within the allocated $N_{RUS}$ trials, the effect of decoherence does not increase with respect to CSS-hFC. 

We plot the simulated fault-tolerant region of CSS-hFC running an adaptive RUS protocol for $N_{RUS}=10$ in Figure \ref{fig:adaptive_rus_protocol}. We see that the adaptive protocol follows, and sometimes goes beyond, the fault-tolerant envelope obtained by selecting the best performing $X_nZ_n$ schedule for a given loss value. This is expected since condition $(a)$ ensures that we aim for a $X_nZ_n$ baseline at $\varepsilon\in[\varepsilon_{n},\varepsilon_{n+1}[$, but condition $(b)$ allows us to go beyond the cap $C$ and slightly increase the distinguishability tolerance. In Table \ref{tab:probability}, we list, for several pairs of photon loss and success caps, the number of successes with the highest probability and the average number of successes. Each time, the probability mass is concentrated on the cap, which goes in the direction of the initial observation that the RUS protocol naturally generates several successes. However, we see that the average value is above the cap, showing the effect of condition $(b)$. The values also explain the slightly better overall fault tolerance of the adaptive RUS protocol seen in Figure \ref{fig:adaptive_rus_protocol} with respect to the envelope $X_nZ_n$. We did not simulate beyond $X_3Z_3$ and therefore cannot go beyond a cap of three successes. The last value in the table shows that we could expect some better performances from what is displayed in Figure \ref{fig:adaptive_rus_protocol} in the region of low loss; see Appendix \ref{ap:adaptive RUS} for details on the computation of the values in the table.

\begin{table}[h]
\centering
\caption{Expectation and highest probability value for the number of successes $S$ for selected pairs of loss $\varepsilon$ and success cap $C$. The starred pair was not simulated.}
\setlength{\tabcolsep}{2pt}
    \begin{ruledtabular}
        \begin{tabular}{ccccc}
            $(\varepsilon, C)$ & $(4\%,1)$ & $(2\%,2)$ & $(1\%,3)$ & $(1\%,4)^*$\\
            \hline
            $\text{argmax}_{s}\mathbb{P}[S=s]$ & $1$ & $2$ & $3$ & $4$\\
            $\mathbb{E}[S]$ & $1.4$ & $2.27$ & $3.1$ & $3.8$\\
        \end{tabular}
    \end{ruledtabular}
\label{tab:probability}
\end{table}

\begin{figure*}[t!]
    \centering
    \includegraphics[width=\textwidth]{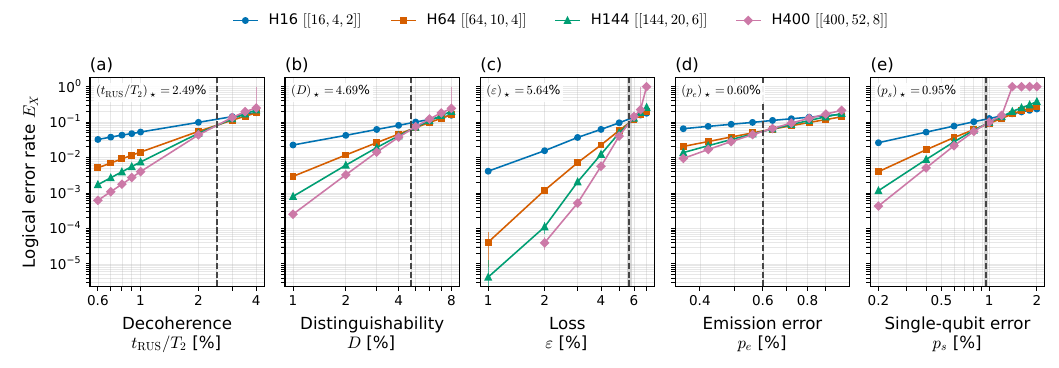}
    \caption{Logical Error Rate per logical qubit as a function of the relevant error parameter for $(a)$ decoherence $t_{RUS}/T_2$, $(b)$ distinguishability $D$, $(c)$ photon loss $\varepsilon$, $(d)$ emission errors $p_e$ and $(e)$ $\mathsf{H}$ gate error $p_s$ for the CSS-hypFC. The sharp jump that can be observed for H400 on photon loss and $\mathsf{H}$ gate error is purely an effect of sampling. At high noise, the logical error rate of the memory experiment plateaus at $1-1/2^k$ with $k$ the number of logical qubits of the code. As the number of logical qubits is large for H400, precise sampling is required to resolve $1-1/2^k$ from $1$ and avoid a sharp jump.}
    \label{fig:css-hypfc_thresholds}
\end{figure*}

\subsection{\texorpdfstring{$\{8,3\}$ CSS-hypFC}{}}

In Figure \ref{fig:css-hypfc_thresholds}, we present the curves of the logical error rate per qubit against the relevant error parameters for CSS-hypFC $\{8,3\}$. The circuits were simulated using the hyperbolic geometry data provided by the authors of \cite{fahimniya2024faulttoleranthyperbolicfloquetquantum}.  Logical error rates are computed by recording a logical error when at least one logical qubit suffers a logical error in $\X$ memory experiments consisting of $4d$ rounds where the distance can be read from Figure \ref{fig:css-hypfc_thresholds}. The logical error rate per qubit is then computed assuming that logical qubits are i.i.d when it comes to logical errors \footnote{This is an idealization, especially for high-encoding rate codes whose logical qubits may share a lot of physical qubits in their support and whose logical errors may exhibit correlations.}. Individual thresholds are reported in Table \ref{tab:individual-thresholds} in the dedicated column. We see that the performance of the CSS-hypFC is on par with its Euclidean counterpart CSS-hFC. However, these codes require non-local connectivity, where the CSS-hFC does not. Even if the SPOQC architecture allows non-local connectivity between qubits in a much simpler way than other platforms, the impact of these non-local connections needs to be properly modeled, as in \cite{Sutcliffe_2025}. A complete teraquop analysis would be necessary to determine whether the CSS-hypFC is a more scalable route than the CSS-hFC. 

%% file: sections/sec_conclusion.tex
\section{Conclusion}

We investigated the implementation of the CSS honeycomb code, the CSS honeycomb code with repeated checks, and the hyperbolic CSS honeycomb code on spin-photon interfaces such as the SPOQC architecture. We evaluated their performance under three previously studied error mechanisms, namely, photon loss, photon distinguishability, spin decoherence, and two additional error types: single-qubit gate errors and emission errors. Our numerical simulations show that, with the CSS honeycomb Floquet code, the SPOQC architecture can tolerate photon-loss rates up to $7.4\%$ in the ideal case and $7.1\%$ if we realistically cap the number of trials of the RUS gate, distinguishability up to $5.3\%$, spin-decoherence rate up to $2.9\%$, spin-photon emission-error rates up to $0.8\%$, and physical $\mathsf{H}$ gate infidelity up to $1.1\%$. All these thresholds exceed the values reported in~\cite{dessertaine2026enhancedfaulttolerancephotonicquantum}, without requiring any hardware modifications. The repeated-check variant offers a tradeoff between the loss and distinguishability thresholds, and we introduced an adaptive technique that allows the protocol to benefit from increased tolerance to both error types simultaneously. Finally, we showed that the performance of the $\{8,3\}$ hyperbolic CSS honeycomb code for loss, distinguishability and decoherence are comparable with the Euclidian version.

%% file: sections/sec_misc_end.tex
\section*{Author contributions}

T.D. wrote the code, performed simulations, wrote the manuscript, and overall led the project. 
P.C. wrote the code and performed simulations. S.M. derived the error model for the spin-photon emission error. B.B. supervised the project and helped write the manuscript.


\section*{Acknowledgements}

We would like to thank the team at the Mitsubishi Information Technology Research \& Development Center for allowing us to see the code from \cite{OzawaEtAl2025} in advance, although we ended up not using it.

T.D. would like to thank Grégoire de Gliniasty, Rafail Frantzeskakis, Katia Hakem, and Stephen Wein for fruitful discussion about the architecture and error model. T.D. warmly thanks Katia Hakem for thoroughly proofreading the article.

This work has been co-funded by the Horizon-CL4 program under the grant agreement 101135288 for the EPIQUE project and by the PROQCIMA and TUF-TOPIQC programs within the French National Quantum Strategy (France 2030).

\section*{Disclosure of AI use}

GPT 5.6 Sol and GPT 6 Astra were used to plot the results, write some parts of this manuscript, and implement the adaptive RUS protocol. T.D. had the idea of the adaptive RUS protocol and refined it with Claude Fable 5.1. The authors assume full responsibility for the results of this manuscript.

%% file: sections/appendices/ap_error_modeling.tex
\section{Error modeling}

\input{sections/appendices/ap_emission_error}

\input{sections/appendices/ap_loss}

%% file: sections/appendices/ap_emission_error.tex
\subsection{Modeling spin-photon emission error}
\label{ap:emission_error}

In previous works on the SPOQC architecture \cite{dessertaine2026enhancedfaulttolerancephotonicquantum, Gliniasty2024Spin}, we use a simple representation of the spin-photon interaction. The quantum dot is excited from a ground state $\ket{\uparrow/\downarrow}$ to an excited state $\ket{\uparrow \downarrow \Uparrow/\downarrow \uparrow \Downarrow}$. From there, the dot relaxes back to its initial state by emitting a right- or left-polarized photon depending on the excited transition. The effective ideal emission operator is an isometry given by 
\begin{equation}
    V = \dyad{\uparrow R}{\uparrow} + \dyad{\downarrow L}{\downarrow}.
    \label{apeq:ideal_em}
\end{equation}
We will denote by $\mathcal{V}$ the ideal emission map such that $\mathcal{V}[\rho]=V^{\otimes n}\rho (V^\dagger)^{\otimes n}$ for a system of $n$ spins. 

\subsubsection{Impact of the static magnetic field}

Now, the presence of the static magnetic field will change this interaction through mixing of the transitions. Let us consider this impact through the analysis of state trajectories. We begin by assuming a simple master equation for the evolution of the system including precession in the external field and the spontaneous emission of photons
\begin{equation}
    \dot{\rho} = -i[H,\rho] + \sqrt{\frac{\gamma}{2}}(\mathcal{D}_{\sigma_{R}}(\rho) +\mathcal{D}_{\sigma_{L}}(\rho)),
\end{equation}
where, 
\begin{equation}
    H =  \frac{\omega_{g}}{2}\sigma_{x}^{(g)} + \frac{\omega_{e}}{2}\sigma_{x}^{(e)}, \quad \sigma_{R} = \dyad{\uparrow}{\Uparrow}, \quad \sigma_{L} = \dyad{\downarrow}{\Downarrow}.
\end{equation} 
Here, $\omega_{g} (\omega_{e})$ is the Larmor frequency in the ground (excited) state, $\sigma_{x}^{(g)} (\sigma_{x}^{(e)})$ is the Pauli $x$ operator in the ground (excited) state and $\gamma$ is the decay rate of both excited states. The dissipater terms are defined as $\mathcal{D}_{\sigma}(\rho) = \sigma\rho\sigma^{\dagger} -\frac{1}{2}\{\sigma^{\dagger}\sigma,\rho\}$ and we make use of condensed spin state labels where the states $\ket{\uparrow\downarrow\Uparrow}, \ket{\downarrow\uparrow\Downarrow}$ become $\ket{\Uparrow}, \ket{\Downarrow}$ respectively. We are interested in the case where a single photon is emitted from the system. Thus, we unravel the dynamics into periods where no photons are emitted interrupted by a jump in the system corresponding to the emission of a single photon. In general, the dynamics of a system evolving under a master equation conditioned on the emission of no photons is given by a Zero Photon Generator (ZPG) \cite{PhysRevA.109.023713}. This is constructed by subtracting the operators responsible for mapping the system from its excite state to its ground state. In this simple model this reduces to an effective Hamiltonian that describes the zero photon evolution given by, 
\begin{equation}
    H_{eff} =  -\frac{i\gamma}{2}(\dyad{\Uparrow}{\Uparrow} + \dyad{\Downarrow}{\Downarrow}) + \frac{\omega_{g}}{2}\sigma_{x}^{(g)} + \frac{\omega_{e}}{2}\sigma_{x}^{(e)}.
\end{equation}
We proceed in the single excitation limit. Denote $\tau$ as the time that a photon is emitted from the system. Then a basis for the input spin space and output spin-photon space can be defined as $\{\ket{\uparrow},\ket{\downarrow}\}$ and $\{\ket{\uparrow}a_{R}^{\dagger}(\tau)\ket{0}, \ket{\uparrow}a_{L}^{\dagger}(\tau)\ket{0}, \ket{\downarrow}a_{R}^{\dagger}(\tau)\ket{0}, \ket{\downarrow}a_{L}^{\dagger}(\tau)\ket{0}\}$ respectively, where $a_{p}^{\dagger}(\tau)$ is the creation operator for a photon of polerisation $p$ at time $\tau$. An arbitrary map between these spaces can be written as 
\begin{equation}
     \sum_{i,j,k}\alpha_{ijk}(t,\tau)\ket{j}a_{k}^{\dagger}(\tau)\ket{0}\bra{i}.
\end{equation}
Writing the photon states as a tensor product over time and polarisation degrees of freedom and regrouping gives,
\begin{equation}
   \ket{\tau} V(t,\tau) = \ket{\tau}(\dyad{\psi_{\uparrow R}(t,\tau) R}{\uparrow} + \dyad{\psi_{\uparrow L}(t,\tau) L}{\uparrow} + \dyad{\psi_{\downarrow R}(t,\tau) R}{\downarrow} + \dyad{\psi_{\downarrow L}(t,\tau) L}{\downarrow}).
\end{equation}

Noticing $\ket{\psi_{ij}}$ must be the state of the spin system conditioned on the emission of a $j$ polarised photon at time $\tau$ given that it started in state $i$ allows this map to be connected to the dynamical equations already derived.
\begin{equation}
    \ket{\psi_{ij}(t,\tau)} = \mathcal{U}_{g}(t,\tau)J_{j}\mathcal{U}_{e}(\tau,0)\mathcal{P}\ket{i}
\end{equation}
Where $\mathcal{U}_{g}(t,t_{0})$ ($\mathcal{U}_{e}(t,t_{0})$) represents the time evolution generated in the ground (excited) state subspace.
$\mathcal{P}$ describes the transformation due to the ideal instantaneous $H$ polarised $\pi$ excitation pulse. $J_{j}$ is the collapse operator for the emission of a $j$ polarised photon (eg $J_{R} = \sqrt{\gamma}\dyad{\uparrow}{\Uparrow}$). This gives us a time resolved emission map. However, the full state generated by emission is the superposition of all possible emission times. Therefore, the full emission isometry is written as
\begin{equation}
    \tilde{V}(t) = \int_{0}^{\infty}d\tau\ket{\tau}V(t,\tau).
\end{equation}
Showing that with full time resolution the emission process would keep the system in a pure state. In the detection scheme, we do not resolve this time information, thus the true channel of this emission process comes from tracing over this time degree of freedom. Applying this to an arbitrary input state we get 
\begin{align}
    \tilde{\mathcal{V}}[\rho]=\text{Tr}_{time}(\tilde{V}(t)\rho\tilde{V}^{\dagger}(t))&=\int_{0}^{\infty}\int_{0}^{\infty}d\tau d\tau'V(t,\tau) \rho V^{\dagger}(t,\tau')\text{Tr}_{time}(\dyad{\tau}{\tau'})\notag\\
    &=\int_{0}^{\infty}\int_{0}^{\infty}d\tau d\tau'V(t,\tau)\rho V^{\dagger}(t,\tau')\delta(\tau-\tau')\notag\\
\intertext{such that the emission map reads}
    \tilde{\mathcal{V}}[\rho]&= \int_{0}^{\infty}V(t,\tau)\rho V^{\dagger}(t,\tau)d\tau.
\end{align}

\subsubsection{Ground state precession}
The framework expressed here allows one to study the errors introduced by any arbitrary unitary evolution in the ground or excited state subspaces. For the purposes on this work we limit the analysis to the case of ground state precession only and leave the more general case to future work. Setting $\mathcal{U}_{g}(t) = \exp(-i\frac{\omega_{g}}{2}\sigma_{x}t)$ and  $\mathcal{U}_{e}(\tau) = e^{-\frac{\gamma\tau}{2}}I$, we have
\begin{align}
    \ket{\psi_{\uparrow R}} &= \sqrt{\gamma}\mathcal{U}_{g}(t)e^{-\frac{\gamma\tau}{2}}\mathcal{U}_{g}(-\tau)\ket{\uparrow} \\
      \ket{\psi_{\uparrow L}} &= \mathcal{U}_{g}(t-\tau)J_{L}\mathcal{U}_{e}(\tau)\ket{\Uparrow} =0\\
        \ket{\psi_{\downarrow R}} &= \mathcal{U}_{g}(t-\tau)J_{R}\mathcal{U}_{e}(\tau)\ket{\Downarrow} = 0\\
          \ket{\psi_{\downarrow L}} &= \sqrt{\gamma}\mathcal{U}_{g}(t)e^{-\frac{\gamma\tau}{2}}\mathcal{U}_{g}(-\tau)\ket{\downarrow}.
\end{align}
From these states we build
\begin{equation}
    V(t,\tau)  =\sqrt{\gamma}e^{-\frac{\gamma\tau}{2}}\mathcal{U}_{g}(t)\left(\cos\left(\frac{\omega_{g}\tau}{2}\right)\Id + i\sin\left(\frac{\omega_{g}\tau}{2}\right)\X\right)V
\end{equation}
with $V$ the ideal emission operation defined in Equation \eqref{apeq:ideal_em}. The $\X$ error is on the spin degree of freedom, so should be understood as $\X_{sp}\otimes \Id_{ph}$. From this the full map is derived
\begin{equation}
    \tilde{V}[\rho] = \frac{1}{2(\omega_{g}^{2} + \gamma^{2})}\mathcal{U}_{g}(t)\left((\omega_{g}^{2}+2\gamma^{2})V\rho V^{\dagger} +i\omega_{g}\gamma(\X V\rho V^{\dagger} - V\rho V^{\dagger}\X) +\omega_{g}^{2}\X V\rho V^{\dagger}\X\right)\mathcal{U}^{\dagger}_{g}(t).
\end{equation}
This reduces to the ideal emission map when $\omega_{g} = 0$. The noisy channel gives the same bit flip probability as derived in similar treatments \cite{PhysRevLett.103.113602, x983-pznx} showing the validity of this method. The Pauli non-diagonal terms of this channel indicate that the spin-photon error is coherent in full generality. We can eliminate this coherence by shifting the precession experienced by the spin as $\mathcal{U}_{g}(t)\to \mathcal{U}_{g}(t-T+T)$, which yields
\begin{align*}
    \tilde{\mathcal{V}}[\rho] =\mathcal{U}_{g}(t-&T)\left[\left(\frac{1}{2} + \frac{\gamma}{2\sqrt{\omega_{g}^{2}+\gamma^{2}}}\cos(\omega_{g}T - \theta_{lag})\right)V\rho V^{\dagger}
    -i \frac{\gamma}{2\sqrt{\omega_{g}^{2}+\gamma^{2}}}\sin(\omega_{g}T - \theta_{lag})(\X V\rho V^{\dagger} - V\rho V^{\dagger} \X)\right.\\
    &+\left.\left(\frac{1}{2} -\frac{\gamma}{2\sqrt{\omega_{g}^{2}+\gamma^{2}}}\cos(\omega_{g}T - \theta_{lag})\right)\X V\rho V^{\dagger} \X\right]\mathcal{U}^{\dagger}_{g}(t-T),
\end{align*}
where $\theta_{lag} = \arctan\left(\frac{\omega_{g}}{\gamma}\right)$. Recalling that we have the freedom to choose $T$ gives us the ability to cancel out the interference terms, such that letting $T = \frac{\theta_{lag}}{\omega_{g}}$ reduces this to a Pauli error channel followed by shifted precession. Thus, the final emission map is written as 
\begin{equation}
     \tilde{\mathcal{V}}[\rho] =\mathcal{U}_{g}\left(t-\frac{\theta_{lag}}{\omega_{g}}\right)\left(\cos^{2}\left(\frac{\theta_{lag}}{2}\right)V\rho V^{\dagger}
    +\sin^{2}\left(\frac{\theta_{lag}}{2}\right)\X V\rho V^{\dagger}\X\right)\mathcal{U}^{\dagger}_{g}\left(t-\frac{\theta_{lag}}{\omega_{g}}\right).
\end{equation}
The coherent remainder can be absorbed in the definition of the gates that we perform. We can thus write the emission map as the ideal map followed by a bit-flip error on the spin 
\begin{equation}
     \tilde{\mathcal{V}}[\rho]:=(\mathcal{B}_e\circ\mathcal{V})[\rho],
\end{equation}
with 
\begin{equation}
    \mathcal{B}_e[\rho]=\cos^{2}\left(\frac{\theta_{lag}}{2}\right)\rho 
    +\sin^{2}\left(\frac{\theta_{lag}}{2}\right)\X \rho \X.
\end{equation}

\subsubsection{Composing the error channel}

In the SPOQC architecture, RUS gates rely on a potential series of photonic emissions. Each of them being noisy, we must understand how the bit flip error compose together. Letting $\mathcal{B}_e^{(n)}$ be the $n$-fold composition of $\mathcal{B}_e$, we have
\begin{equation}
    \mathcal{B}_e^{(n)}[\rho]=(1-p_{e,n})\rho+p_{e,n}\X\rho\X,
\end{equation}
with $p_{e,n+1}=p_{e,1}(1-p_{e,n})+p_{e,n}(1-p_{e,1})$. We can readily check that 
$$p_{e,n}=\frac{1-\cos^n{\theta_{lag}}}{2},$$
satisfies the previous induction equation and we recover the value from the main text, recalling that $\theta_{lag}=\arctan({\omega_g/\gamma})$.

%% file: sections/appendices/ap_loss.tex
\subsection{Modelling photon loss}
\label{ap:loss}

As explained in the main text, we chose to model photon loss with the beam-splitter model \cite{oszmaniec2018classical}. To each photonic mode $i$, we associate a \emph{dump} mode $d_i$ in the linear optical setup where photons can be routed with beam-splitters with transmission $\sqrt{\varepsilon}$, whose action on the photonic system is denoted by $\mathcal{U}_{\varepsilon}$. Photons channeled to the dump modes are then discarded from the system which is equivalent to tracing out the dump modes. The loss channel is therefore $\mathcal{L}=\Tr_{d}\circ\,\mathcal{U}_{\varepsilon}$. Because of linearity, loss can be commuted at any point in the setup \cite{oszmaniec2018classical} such that we can assume that loss happens directly after emission, before any linear transformation on the modes, to make computations easier. With photonic qubit described using path-encoding, we associate creation (and annihilation) operators $a_j^\dagger$ creating a photon in mode $j$: $\ketzeroph=a_0^\dagger\ket{\overline{00}}$ and $\ketoneph=a_1^\dagger\ket{\overline{00}}$, with $\ket{\overline{00}}$ the two-mode photonic vacuum. From an initial single spin density matrix $\rho=\sum_{ij}\rho_{ij}\dyad{i}{j}$, photon emission yields the spin photon density matrix $\mathcal{V}[\rho]:=V\rho V=\sum_{ij}\rho_{ij}\dyad{i}{j}\otimes a_{i}^\dagger\ketbra{\overline{00}}a_j$. After the loss-modeling beam-splitter, we get 
\begin{equation*}
    (\mathcal{U}_{\varepsilon}\circ\mathcal{V})[\rho]=\sum_{ij}\rho_{ij}\dyad{i}{j}\otimes\left(\sqrt{1-\varepsilon}a_i^\dagger+i\sqrt{\varepsilon}a_{d_i}^\dagger\right)\ketbra{\overline{00}}\left(\sqrt{1-\varepsilon}a_j^\dagger-i\sqrt{\varepsilon}a_{d_j}^\dagger\right)^\dagger.
\end{equation*}
Tracing out dump modes yields 
\begin{equation*}
    (\mathcal{L}\circ\mathcal{V})[\rho]=\sum_{ij}\rho_{ij}\dyad{i}{j}\otimes\left((1-\varepsilon) a_i^\dagger\ketbra{\overline{00}}a_j+\varepsilon\delta_{ij}\ketbra{\overline{00}}\right),
\end{equation*}
with $\delta_{ij}$ the Kronecker symbol such that $\delta_{ij}=1$ if $i=j$ and $0$ otherwise. We can rewrite the previous equation as
\begin{equation}
    \mathcal{L}\circ\mathcal{V}=(1-\varepsilon)\mathcal{V}+\varepsilon\mathcal{C},
    \label{apeq:rho_lossy_1}
\end{equation}
where $\mathcal{C}_i$ denotes the completely dephasing channel $\mathcal{C}_i[\rho]=\frac{1}{2}(\rho+\Z_i\rho\Z_i)$ (where the index can be omitted when there is no ambiguity) that spin $i$ suffers whenever its photon is lost, which we read from the second term of Equation \eqref{apeq:rho_lossy_1}. We can extend the effect of loss after emission on a system with two-spins ~\footnote{For all intents and purposes, we only need to extend it to $n=2$ spins as the we never consider operations with more than two photons involved in this papers. We can extend the formalism to any number of spins but notations quickly become cumbersome.} which reads
\begin{equation}
    \mathcal{L}\circ\left(\mathcal{V}^{\otimes 2}\right)=(1-\varepsilon)^2\mathcal{V}^{\otimes 2}+\varepsilon(1-\varepsilon)\left(\mathcal{V}\otimes\mathcal{C}_2+\mathcal{C}_1\otimes\mathcal{V}\right)+\varepsilon^2\mathcal{C}_1\otimes\mathcal{C}_2,
    \label{apeq:rho_lossy_2}
\end{equation}
and where each term corresponds to a situation where no photon, one photon or two photons were lost.

%% file: sections/appendices/ap_rus_gate.tex
\section{\texorpdfstring{The $ZZ$ parity measurement RUS gate}{}}
\label{ap:rus}

The $ZZ$ parity measurement RUS gate is a quantum instrument that allows to perform a $ZZ$ parity measurement between remote quantum dots' spin qubits. It leverages the entanglement generated after excitation of the quantum dot between the emitted relaxation photon's polarization and the state of the spin. As it is a quantum instrument, it acts on the joint system $\{\text{spins}+\text{photons}+\text{classical records}\}$ each part respectively refereed to with labels $sp$, $ph$ and $cl$ when necessary. 

\paragraph{Spin state} We use the density matrix formalism to describe the spin state and will consider a generic state 
\begin{equation}
    \rho=\sum_{ijkl}\rho_{ij,kl}\ketbra{ij}{kl}.
\end{equation}

\paragraph{Photonic state} The photonic belongs to a 4-mode Fock space, where state vectors will be denoted by
$$\ket{\overline{n_0n_1n_2n_3}}:=\frac{(a_0^\dagger)^{n_0}}{\sqrt{n_0}!}\frac{(a_1^\dagger)^{n_1}}{\sqrt{n_1}!}\frac{(a_2^\dagger)^{n_2}}{\sqrt{n_2}!}\frac{(a_3^\dagger)^{n_3}}{\sqrt{n_3}!}\ket{\overline{0000}},$$
where the mode-creation (and associated mode-annihilation operators) are defined in the standard way along with the photonic vacuum. In the following, we will use the short-hand $\ket{\overline{0}}$ for the photonic vacuum for clarity.

\paragraph{Classical record} We will use a bit register consisting of $5+\log_2\lceil N_{RUS}\rceil$ with $N_{RUS}$ the number of allowed repetition of the RUS gate and represented as follows
\begin{equation}
\left(\registerseven{m}{z_a}{z_b}{s}{k}{e}{r}\right).
\end{equation}
The first bit $m$ encodes the measurement record interpreted from the RUS gate outcomes. The next two bits $z_a z_b$ encode the possible $\Z$ corrections that one needs to track in the Pauli frame as a result of the repeats of the RUS gate. The next numbers $s$ and $k$ are both encoded in $\log_2\lceil N_{RUS}\rceil$ and records the number of trials before success and the number of one-photon detection patterns recorded when repeating the RUS gate. Bit $e$ records whether at least one zero-photon detection pattern was recorded. Finally, bit $r$ indicates whether the RUS gate can be stopped. The way this classical articulates with execution of the RUS gate will become clear in the next sections. Before any trial, the initial register is 
\begin{equation}
    \register{0000000}.
\end{equation}

\paragraph{Noiseless instrument} We will denote by $\mzz$ the ideal $ZZ$ parity measurement instrument
$$\mzz[\rho]=\Pi_+\rho\Pi_+\otimes(m=0)+\Pi_-\rho\Pi_-\otimes(m=1),$$
with $\Pi_{\pm}=(\Id\pm \Z\Z)/2$ the projector on the $\pm$ eigenspace of $ZZ$ associated to classical measurement bit $(0/1)$.

\subsection{Noiseless case}

In this section, we lay the foundations of the RUS gate in the noiseless case. Understanding this 

\subsubsection{Fundamental cycle of the RUS gate}

The RUS gate repeats three steps $(a)$ emission $\mathcal{U}_{a}$, $(b)$ linear-optical interference $\mathcal{U}_{b}$, and $(c)$ detection and interpretation $\mathcal{U}_{c}$, each described by a transformation of the system $\{\text{spin}+\text{photon}\}$. The full cycle is generated by
\begin{equation}
    \mathcal{U}_{cycle}:=\mathcal{U}_{c}\circ\mathcal{U}_{b}\circ\mathcal{U}_{a}.
\end{equation}

\paragraph{Emission} Quantum dots $a$ and $b$ both emit photons: right-polarized photons from $a$ (resp. $b$) are channeled towards mode $0$ (resp. $2$), while left-polarized photons are channeled towards modes $1$ (resp. $3$). From a two-spin initial density matrix with no photons $\rho=\sum_{ijkl}\rho_{ij,kl}\ketbra{ij}{kl}\otimes\fourvac$, the emission process therefore yields
\begin{equation}
    \mathcal{U}_{a}[\rho]:=V^{\otimes 2}\rho (V^\dagger)^{\otimes 2}=\sum_{ijkl}\rho_{ij,kl}\ketbra{ij}{kl}\otimes a_i^\dagger a_{j+2}^{\dagger}\fourvac a_k a_{l+2}.
    \label{apeq:post_em_spinphoton}
\end{equation}
\paragraph{Linear-optical interference} These photons are routed into a four-mode linear optical circuit performing a linear transformation on the input modes $a_i^\dagger\to\sum_jU_{ij}a_j^\dagger$ described by a matrix
\begin{equation}
    U=\frac{1}{2}
    \begin{pmatrix}
        1 & 1 & 1 & -1\\
        1 & 1 & -1 & 1\\
        1 & -1 & 1 & 1\\
        -1 & 1 & 1 & 1
    \end{pmatrix}.
\end{equation}
This unitary matrix corresponds to the linear interferometer from \cite{dessertaine2026enhancedfaulttolerancephotonicquantum}. From this matrix, we can deduce the transformation of the product $a_i^\dagger a_{j+2}^\dagger$ from Eq. \eqref{apeq:post_em_spinphoton}
\begin{equation}
    \begin{aligned}
        4a_i^\dagger a_{j+2}^\dagger\overset{\mathcal{U}_{b}}{\longrightarrow}\;&(a_0^\dagger+a_1^\dagger+(-1)^i a_2^\dagger-(-1)^i a_3^\dagger)((-1)^j a_0^\dagger-(-1)^ja_1^\dagger+a_2^\dagger+a_3^\dagger)\\
        &=(-1)^j (a_0^\dagger)^2-(-1)^j (a_1^\dagger)^2+(-1)^i (a_2^\dagger)^2-(-1)^i (a_3^\dagger)^2\\
        &\quad+a_0^\dagger a_2^\dagger (1+(-1)^{i+j})+a_0^\dagger a_3^\dagger(1-(-1)^{i+j})+a_1^\dagger a_2^\dagger (1-(-1)^{i+j})+a_1^\dagger a_3^\dagger(1+(-1)^{i+j}),
    \end{aligned}
    \label{apeq:lo_transfo}
\end{equation}
and similarly for $a_k a_{l+2}$. 
We group terms with the same photonic output excitations to deduce the effect on the spin state as
\begin{align*}
    16\left(\mathcal{U}_{b}\circ\mathcal{U}_{a}\right)[\rho]&=\left(\sum_{ijkl}\rho_{ij,kl}(-1)^{j+l}\ketbra{ij}{kl}\right)\otimes\left((a_0^\dagger)^2\fourvac (a_0)^2+(a_1^\dagger)^2\fourvac (a_1)^2\right)\\
    &+\left(\sum_{ijkl}\rho_{ij,kl}(-1)^{i+k}\ketbra{ij}{kl}\right)\otimes\left((a_2^\dagger)^2\fourvac (a_2)^2+(a_3^\dagger)^2\fourvac (a_3)^2\right)\\
    &+\left(\sum_{ijkl}\rho_{ij,kl}(1+(-1)^{i+j})(1+(-1)^{k+l})\ketbra{ij}{kl}\right)\otimes a_0^\dagger a_2^\dagger \fourvac a_0 a_2\\
    &+\left(\sum_{ijkl}\rho_{ij,kl}(1+(-1)^{i+j})(1+(-1)^{k+l})\ketbra{ij}{kl}\right)\otimes a_1^\dagger a_3^\dagger \fourvac a_1 a_3\\
    &+\left(\sum_{ijkl}\rho_{ij,kl}(1-(-1)^{i+j})(1-(-1)^{k+l})\ketbra{ij}{kl}\right)\otimes a_1^\dagger a_2^\dagger \fourvac a_1 a_2\\
    &+\left(\sum_{ijkl}\rho_{ij,kl}(1-(-1)^{i+j})(1-(-1)^{k+l})\ketbra{ij}{kl}\right)\otimes a_0^\dagger a_3^\dagger \fourvac a_0 a_3\\
    &+(\text{coherent photonic terms}).
\end{align*}
For each term, the spin part can be reinterpreted as a channel. Using $\Pi_{\pm}=(I\pm\Z_a\Z_b)/2$, we have 
\begin{equation}
\begin{aligned}
    \left(\mathcal{U}_{b}\circ\mathcal{U}_{a}\right)[\rho]&=\frac{1}{16}\Z_b\rho \Z_b\otimes\left((a_0^\dagger)^2\fourvac (a_0)^2+(a_1^\dagger)^2\fourvac (a_1)^2\right)\\
    &+\frac{1}{16}\Z_a\rho \Z_a\otimes\left((a_2^\dagger)^2\fourvac (a_2)^2+(a_3^\dagger)^2\fourvac (a_3)^2\right)\\
    &+\frac{1}{4}\Pi_+\rho\Pi_+\otimes \left(a_0^\dagger a_2^\dagger \fourvac a_0 a_2+a_1^\dagger a_3^\dagger \fourvac a_1 a_3\right)\\
    &+\frac{1}{4}\Pi_-\rho\Pi_-\otimes \left(a_1^\dagger a_2^\dagger \fourvac a_1 a_2+a_0^\dagger a_3^\dagger \fourvac a_0 a_3\right)\\
    &+(\text{coherent photonic terms}).
\end{aligned}
\end{equation}
\paragraph{Detection} Photons are detected at the output modes with Photon-Number Resolving (PNR) detectors that perform the POVM $\{\ketbra{\overline{n_0n_1n_2n_3}},n_i\in\mathbb{N}\}$. The detection destroys photons such that it converts any occupation state $\ket{\overline{n_0n_1n_2n_3}}$ into a a string of detector clicks and photonic vacuum. For simplicity, we will just keep the occupation state vectors to denote the clicks we get at the output, such that the post-detector state yields
\begin{equation}
\begin{aligned}
    \mathcal{U}_{cycle}[\rho]:=\left(\mathcal{U}_{c}\circ\mathcal{U}_{b}\circ\mathcal{U}_{a}\right)[\rho]&=\frac{1}{8}\Z_b\rho \Z_b\otimes\left(\ketbra{\overline{2000}}{\overline{2000}}+\ketbra{\overline{0200}}{\overline{0200}}\right)\\
    &+\frac{1}{8}\Z_a\rho \Z_a\otimes\left(\ketbra{\overline{0020}}{\overline{0020}}+\ketbra{\overline{0002}}{\overline{0002}}\right)\\
    &+\frac{1}{4}\Pi_+\rho\Pi_+\otimes \left(\ketbra{\overline{1010}}{\overline{1010}}+\ketbra{\overline{0101}}{\overline{0101}}\right)\\
    &+\frac{1}{4}\Pi_-\rho\Pi_-\otimes\left(\ketbra{\overline{1001}}{\overline{1001}}+\ketbra{\overline{0110}}{\overline{0110}}\right).
\end{aligned}
\label{apeq:rus_instrument}
\end{equation}
Each click pattern from Eq. \eqref{apeq:rus_instrument} heralds the associated spin transformation. When two photons are bunched in a mode, no entanglement has been generated, the process needs to be repeated and a $\Z$ correction tracked. However, detecting a single photon in each pair of modes $0/1$ and $2/3$ heralds successful entanglement and the process can be stopped. In these cases, the click pattern is converted into a measurement record consistent with the projector $\Pi_{\pm}$ applied.

\subsubsection{Classical processing}

After each cycle, an processing, performed entirely classically, must decide whether the process needs to be repeated, interpret the occupation in terms of measurement record and tracked corrections. All can be performed using a simple look-up table (LUT) that acts on the classical record and is represented by a process map $\mathcal{P}$. From an already existing record $\left(\registerseven{m}{z_a}{z_b}{s}{k}{e}{r}\right)$, the LUT acts as
\begin{equation}
    \begin{aligned}
        \left.\begin{matrix}
            \ket{\overline{2000}}\\
            \ket{\overline{0200}}
        \end{matrix}\right\}&\overset{\mathcal{P}}{\longrightarrow} \left(\registerseven{0}{z_a}{(z_b\oplus 1)}{s+1}{k}{e}{0}\right)\\
        \left.\begin{matrix}
            \ket{\overline{0020}}\\
            \ket{\overline{0002}}
        \end{matrix}\right\}&\overset{\mathcal{P}}{\longrightarrow}  \left(\registerseven{0}{(z_a\oplus 1)}{z_b}{s+1}{k}{e}{0}\right)\\
        \left.\begin{matrix}
            \ket{\overline{1010}}\\
            \ket{\overline{0101}}
        \end{matrix}\right\}&\overset{\mathcal{P}}{\longrightarrow}  \left(\registerseven{0}{z_a}{z_b}{s+1}{k}{e}{1}\right),\\
        \left.\begin{matrix}
            \ket{\overline{1010}}\\
            \ket{\overline{0101}}
        \end{matrix}\right\}&\overset{\mathcal{P}}{\longrightarrow}  \left(\registerseven{1}{z_a}{z_b}{s+1}{k}{e}{1}\right).
    \end{aligned}
\end{equation}
Indeed, in the noiseless case, only the measurement, correction trackers, time to success and stopping bit must be modified. Starting from the initial register, the processing step yields the following instrument for a single cycle of the RUS gate
\begin{equation}
\begin{aligned}
    \mathcal{P}[\mathcal{U}_{cycle}[\rho]]&=\frac{1}{4}\rho\otimes\left(\register{0011000}+\register{0101000}\right)+\frac{1}{2}\Pi_+\rho\Pi_+\otimes \register{0001001}+\frac{1}{2}\Pi_-\rho\Pi_-\otimes\register{1001001},
\end{aligned}
\label{apeq:rus_instrument}
\end{equation}
where we do not need to account for the $\Z$ gates since they are now tracked in software thanks to the register. We can be rewrite the expression using the measurement instrument as
\begin{equation}
\begin{aligned}
    \mathcal{P}[\mathcal{U}_{cycle}[\rho]]&=\frac{1}{4}\rho\otimes\left(\register{0011000}+\register{0101000}\right)+\frac{1}{2}\mzz[\rho]\otimes \register{001001},
\end{aligned}
\label{apeq:rus_instrument}
\end{equation}
where the measurement bit is accounted for in the $\mzz$ in the second term and where we can read the noiseless repeat probability $p_r=1/2$ and success probability $p_s=1/2$ as
\begin{equation}
    \begin{aligned}
        \mathcal{P}[\mathcal{U}_{cycle}[\rho]]&=p_r\rho\otimes\left(\frac{\register{0011000}+\register{0101000}}{2}\right)+p_s\mzz[\rho]\otimes \register{001001}.
    \end{aligned}
\label{apeq:rus_instrument}
\end{equation}

\subsubsection{Repeating the cycle}

As long as a successful event is not obtained, we need to repeat the RUS gate. Each of these attempts performs $\mathcal{U}_c$ conditioned on the fact that the previous stopping bit was in state $0$ but does nothing otherwise. The RUS trial is therefore described by
\begin{equation}
    \mathcal{U}^{(1)}=\mathcal{P}\circ(\mathcal{U}_{cycle}\otimes\left(\registerseven{\cdot}{\cdot}{\cdot}{\cdot}{\cdot}{\cdot}{0}\right))+\Id_{sp}\otimes\left(\registerseven{\cdot}{\cdot}{\cdot}{\cdot}{\cdot}{\cdot}{1}\right),
\end{equation}
where we use notation $\left(\registerseven{\cdot}{\cdot}{\cdot}{\cdot}{\cdot}{\cdot}{r}\right)$ to indicate the conditioning on the last register bit, regardless of the other register values. Starting from the initial register, it yields
\begin{equation}
\begin{aligned}
    \mathcal{U}^{(1)}[\rho]&=p_r\rho\otimes\left(\frac{\register{0011000}+\register{0101000}}{2}\right)+p_s\mzz[\rho]\otimes \register{001001}
\end{aligned}
\end{equation}
as expected from Eq. \eqref{apeq:rus_instrument}. A second attempt would yield
\begin{equation}
\begin{aligned}
    \mathcal{U}^{(2)}[\rho]&=p_r^2\rho\otimes\left(\frac{\register{0002000}+\register{0112000}}{2}\right)\\
    &+p_s\mzz[\rho]\otimes\left(\register{001001}+p_r\frac{\register{012001}+\register{102001}}{2}\right).
\end{aligned}
\label{apeq:two_trials}
\end{equation}
In general, we would get, for $T$ trials
\begin{equation}
\begin{aligned}
    \mathcal{U}^{(T)}[\rho]&=p_r^T\rho\otimes\left(\frac{\register{000T000}+\register{011T000}}{2}\mathds{1}_{\{\text{$T$ even}\}}+\frac{\register{001T000}+\register{010T000}}{2}\mathds{1}_{\{\text{$T$ odd}\}}\right)\\
    &+p_s\mzz[\rho]\otimes\left(\register{001001}+\sum_{i=1}^{\lfloor T/2\rfloor}p_r^{2i}\frac{\left(\registersix{0}{1}{2i}{0}{0}{1}\right)+\left(\registersix{1}{0}{2i}{0}{0}{1}\right)}{2}\right.\\
    &\left.\hspace{4cm}+\sum_{i=2}^{\lceil T/2\rceil}p_r^{2i-1}\frac{\left(\registersix{0}{0}{2i-1}{0}{0}{1}\right)+\left(\registersix{1}{1}{2i-1}{0}{0}{1}\right)}{2}\right).
\end{aligned}
\label{apeq:generic_trials}
\end{equation}

\subsubsection{The noiseless RUS channel}

The RUS gate with $N_{RUS}$ trials is therefore described with
\begin{equation}
    \mathcal{U}_{RUS}=\mathcal{U}^{(N_{RUS})},
\end{equation}
which reads the same structure as Eq. \eqref{apeq:generic_trials}. In the noiseless case, the time to success bit is not important such that the RUS instrument can be described as an ideal measurement with probability $1-p_r^{T}$ or an identity with probability $p_r^T$. In the latter case, called abort, we failed to generate entanglement between spins.

\subsection{Distinguishability}
\label{ap:rus_disting}

Photonic distinguishability impacts the linear-optical interference. We simply model distinguishability by endowing the photons with internal degrees of freedom described $\xi$. Creation operators carry this internal state as $a_i^\dagger[\xi]$, meaning that a photon with internal state $\xi$ is created in mode $i$. The commutator of two such creation operators becomes $[a_i[\xi], a_j^\dagger[\phi]]=\delta_{ij}\braket{\xi}{\phi}$. In the following, we will assume that all the overlaps of the internal states are equal, i.e.  $\abs{\braket{\xi_a}{\xi_b}}^2:=1-D$ for photons emitted by spins $a\neq b$. 

In the RUS gate, distinguishability has two effects than can be read out from Eq. \eqref{apeq:lo_transfo} adding internal degrees of freedom
\begin{equation}
    \begin{aligned}
        4a_i^\dagger[\xi_a] a_{j+2}^\dagger[\xi_b]\overset{\mathcal{U}_{b}}{\longrightarrow}&\;(a_0^\dagger[\xi_a]+a_1^\dagger[\xi_a]+(-1)^i a_2^\dagger[\xi_a]-(-1)^i a_3^\dagger[\xi_a])((-1)^j a_0^\dagger[\xi_b]-(-1)^ja_1^\dagger[\xi_b]+a_2^\dagger[\xi_b]+a_3^\dagger[\xi_b])\\
        &=(-1)^j a_0^\dagger[\xi_a]a_0^\dagger[\xi_b]-(-1)^j a_1^\dagger[\xi_a]a_1^\dagger[\xi_b]+(-1)^i a_2^\dagger[\xi_a]a_2^\dagger[\xi_b]-(-1)^i a_3^\dagger[\xi_a]a_3^\dagger[\xi_b]\\
        &\quad+(-1)^j(a_1^\dagger[\xi_a]a_0^\dagger[\xi_b]-a_0^\dagger[\xi_a]a_1^\dagger[\xi_b])+(-1)^i(a_2^\dagger[\xi_a]a_3^\dagger[\xi_b]-a_3^\dagger[\xi_a]a_2^\dagger[\xi_b])\\
        &\quad+a_0^\dagger[\xi_a] a_2^\dagger[\xi_b]+(-1)^{i+j}a_0^\dagger[\xi_b] a_2^\dagger[\xi_a]+a_0^\dagger[\xi_a] a_3^\dagger[\xi_b]-(-1)^{i+j}a_0^\dagger[\xi_b] a_3^\dagger[\xi_a]\\
        &\quad+a_1^\dagger[\xi_a] a_2^\dagger[\xi_b]-(-1)^{i+j}a_1^\dagger[\xi_b] a_2^\dagger[\xi_a]+a_1^\dagger[\xi_a] a_3^\dagger[\xi_b]+(-1)^{i+j}a_1^\dagger[\xi_b] a_3^\dagger[\xi_a].
    \end{aligned}
    \label{apeq:lo_transfo}
\end{equation}

First, from the second line of the last equality, we see that there is a non-zero probability for two distinguishable photons to be detected simultaneously in modes $0/1$ and $2/3$ associated to antisymmetric terms with respect to internal state exchange. Each term yields detection patterns $\ket{\overline{1100}}$ and $\ket{\overline{0011}}$ and affects the spins in the same way as detecting photons in $\ket{\overline{2000}}/\ket{\overline{0200}}$ or $\ket{\overline{0020}}/\ket{\overline{0002}}$. Second, each success patterns term splits into two contributions, for instance
$$\begin{aligned}
    a_0^\dagger[\xi_a] a_2^\dagger[\xi_b]+(-1)^{i+j}a_0^\dagger[\xi_b] a_2^\dagger[\xi_a]&=\frac{a_0^\dagger[\xi_a] a_2^\dagger[\xi_b]+a_0^\dagger[\xi_b] a_2^\dagger[\xi_a]}{2}(1+(-1)^{i+j})+\frac{a_0^\dagger[\xi_a] a_2^\dagger[\xi_b]-a_0^\dagger[\xi_b] a_2^\dagger[\xi_a]}{2}(1-(-1)^{i+j}),\\
    &=\frac{a_0^\dagger[\xi_a] a_2^\dagger[\xi_b]+a_0^\dagger[\xi_b] a_2^\dagger[\xi_a]}{2}(\Pi_+)_{ij}+\frac{a_0^\dagger[\xi_a] a_2^\dagger[\xi_b]-a_0^\dagger[\xi_b] a_2^\dagger[\xi_a]}{2}(\Pi_-)_{ij},
\end{aligned}$$
where the first (resp. second) contribution is associated with symmetrical (resp. antisymmetrical) exchange of the internal states. Using notations $S_{ij}^\dagger[\xi,\phi]=(a_i^\dagger[\xi]a_j^\dagger[\phi]+a_i^\dagger[\phi]a_j^\dagger[\xi])/2$ and $A_{ij}^\dagger[\xi,\phi]=(a_i^\dagger[\xi]a_j^\dagger[\phi]-a_i^\dagger[\phi]a_j^\dagger[\xi])/2$ for symmetrized and antisymmetrized operators with respect to internal states, we have the following equalities
\begin{align}
    \bra{\overline{0}}S_{ij}[\xi_a,\xi_b]S_{ij}^\dagger[\xi_a,\xi_b]\ket{\overline{0}}&=\left(1-\frac{D}{2}\right)(1+\delta_{ij})\\
    \bra{\overline{0}}A_{ij}[\xi_a,\xi_b]A_{ij}^\dagger[\xi_a,\xi_b]\ket{\overline{0}}&=\frac{D}{2}(1-\delta_{ij}).
\end{align}

We can then rewrite the action of the linear optical system in terms of these operators
\begin{align*}
    \left(\mathcal{U}_{b}\circ\mathcal{U}_{a}\right)[\rho]&=\frac{1}{16}\Z_b\rho \Z_b\otimes\left(S_{00}^\dagger[\xi_a,\xi_b]\fourvac S_{00}[\xi_a,\xi_b]+S_{11}^\dagger[\xi_a,\xi_b]\fourvac S_{11}[\xi_a,\xi_b]+4A_{01}^\dagger[\xi_a,\xi_b]\fourvac A_{01}[\xi_a,\xi_b]\right)\\
    &+\frac{1}{16}\Z_a\rho \Z_a\otimes\left(S_{22}^\dagger[\xi_a,\xi_b]\fourvac S_{22}[\xi_a,\xi_b]+S_{33}^\dagger[\xi_a,\xi_b]\fourvac S_{33}[\xi_a,\xi_b]+4A_{23}^\dagger[\xi_a,\xi_b]\fourvac A_{23}[\xi_a,\xi_b]\right)\\
    &+\frac{1}{4}\Pi_+\rho\Pi_+\otimes \left(S_{02}^\dagger[\xi_a,\xi_b]\fourvac S_{02}[\xi_a,\xi_b]+S_{13}^\dagger[\xi_a,\xi_b]\fourvac S_{13}[\xi_a,\xi_b]\right.\\
    &\qquad\qquad\qquad\qquad\left.+A_{12}^\dagger[\xi_a,\xi_b]\fourvac A_{12}[\xi_a,\xi_b]+A_{03}^\dagger[\xi_a,\xi_b]\fourvac A_{03}[\xi_a,\xi_b]\right)\\
    &+\frac{1}{4}\Pi_-\rho\Pi_-\otimes \left(A_{02}^\dagger[\xi_a,\xi_b]\fourvac A_{02}[\xi_a,\xi_b]+A_{13}^\dagger[\xi_a,\xi_b]\fourvac A_{13}[\xi_a,\xi_b]\right.\\
    &\qquad\qquad\qquad\qquad\left.+S_{12}^\dagger[\xi_a,\xi_b]\fourvac S_{12}[\xi_a,\xi_b]+S_{03}^\dagger[\xi_a,\xi_b]\fourvac S_{03}[\xi_a,\xi_b]\right)\\
    &+(\text{coherent photonic terms}).
\end{align*}

The POVM performed by $\mathcal{U}_{c}$ does not resolve internal degrees of freedom and only records the particle number such that, for instance
$$A_{02}^\dagger[\xi_a,\xi_b]\fourvac A_{02}[\xi_a,\xi_b]\overset{POVM}{\longrightarrow}\bra{\overline{0}}A_{02}[\xi_a,\xi_b]A_{02}^\dagger[\xi_a,\xi_b]\ket{\overline{0}}\ketbra{\overline{1010}}{\overline{1010}}.$$
We can thus write the equivalent of Eq. \eqref{apeq:rus_instrument} with photon distinguishability (dropping the photonic vacuum for clarity)
\begin{align*}
    \left(\mathcal{U}_{c}\circ\mathcal{U}_{b}\circ\mathcal{U}_{a}\right)[\rho]&=\Z_b\rho \Z_b\otimes\left(\frac{2-D}{16}\left(\ketbra{\overline{2000}}{\overline{2000}}+\ketbra{\overline{2000}}{\overline{2000}}\right)+\frac{D}{8}\ketbra{\overline{1100}}{\overline{1100}}\right)\\
    &+\Z_a\rho \Z_a\otimes\left(\frac{2-D}{16}\left(\ketbra{\overline{0020}}{\overline{0020}}+\ketbra{\overline{0002}}{\overline{0002}}\right)+\frac{D}{8}\ketbra{\overline{0011}}{\overline{0011}}\right)\\
    &+\frac{1}{4}\Pi_+\rho\Pi_+\otimes \left(\left(1-\frac{D}{2}\right)\left(\ketbra{\overline{1010}}{\overline{1010}}+\ketbra{\overline{0101}}{\overline{0101}}\right)+\frac{D}{2}\left(\ketbra{\overline{0110}}{\overline{0110}}+\ketbra{\overline{1001}}{\overline{1001}}\right)\right)\\
    &+\frac{1}{4}\Pi_-\rho\Pi_-\otimes \left(\frac{D}{2}\left(\ketbra{\overline{1010}}{\overline{1010}}+\ketbra{\overline{0101}}{\overline{0101}}\right)+\left(1-\frac{D}{2}\right)\left(\ketbra{\overline{0110}}{\overline{0110}}+\ketbra{\overline{1001}}{\overline{1001}}\right)\right)
\end{align*}

Finally, the LUT of the interpretation step must be augmented with the new patterns
\begin{equation}
    \begin{aligned}
        \ket{\overline{1100}}&\overset{\mathcal{P}}{\longrightarrow}\left(\registerseven{0}{z_a}{(z_b\oplus 1)}{s+1}{k}{e}{0}\right),\\
        \ket{\overline{0011}}&\overset{\mathcal{P}}{\longrightarrow}\left(\registerseven{0}{(z_a\oplus1)}{z_b}{s+1}{k}{e}{0}\right),
    \end{aligned}
\end{equation}
such that 
\begin{equation}
\begin{aligned}
    \mathcal{U}^{(1)}[\rho]&=p_r\rho\otimes\left(\frac{\register{0011000}+\register{0101000}}{2}\right)+p_s\Pi_+\rho\Pi_+\otimes \left(\left(1-\frac{D}{2}\right)\register{0001001}+\frac{D}{2}\register{1001001}\right)\\
    &+p_s\Pi_-\rho\Pi_-\otimes\left(\left(1-\frac{D}{2}\right)\register{1001001}+\frac{D}{2}\register{0001001}\right),
\end{aligned}
\label{apeq:dist_cycle}
\end{equation}
where we readily see that the measurement part of the channel suffers a classical bit-flip of the measurement record with probability $D/2$
\begin{equation}
    \mathcal{B}[(m)]=\left(1-\frac{D}{2}\right)(m)+\frac{D}{2}(m\oplus 1), 
\end{equation}
with which we rewrite Eq. \eqref{apeq:dist_cycle}
\begin{equation}
\begin{aligned}
    \mathcal{U}^{(1)}[\rho]&=p_r\rho\otimes\left(\frac{\register{0011000}+\register{0101000}}{2}\right)+p_s(\mathcal{B}\circ\mzz)[\rho]\otimes \register{001001},
\end{aligned}
\end{equation}
where $\mathcal{B}$ is understood to have an action only on the measurement record. Repeating the attempts, we would get the exact same structure as Eq.~\eqref{apeq:generic_trials}, replacing $\mzz$ with $\mathcal{B}\circ\mzz$.

\subsection{Photon loss}
\label{ap:rus_photon_loss}

\subsubsection{Effect on the RUS cycle}
 
Since we assume that loss happens after emission and before any linear transformation on the photonic modes (see Appendix \ref{ap:loss}), we must include loss in the first step of the RUS gate description such that
$$\mathcal{U}_{a}\rightarrow\mathcal{L}\circ\mathcal{U}_{a},$$
where $\mathcal{L}$ is the loss channel, whose action on a two-spin state after emission is described by Eq. \eqref{apeq:rho_lossy_2}. From Eq. \eqref{apeq:rho_lossy_2}, the first term corresponds to both photons being transmitted throughout the system and therefore the description of the RUS gate from the previous sections (either noiseless or with distinguishability) applies. The last term is simple to handle since it corresponds to both photons being lost: no light passes through the linear setup and no gates are performed on the spins. They are, however, both dephased and the action of the linear setup reads
\begin{equation}
    \begin{aligned}
        \left(\mathcal{U}_{b}\circ(\mathcal{C}_a\otimes\mathcal{C}_b)\right)[\rho]&=\mathcal{C}_{loss}^{(\infty)}[\rho]\otimes
        \ketbra{\overline{0000}}{\overline{0000}}
    \end{aligned}
\end{equation}
where we dropped the photonic vacuum and where 
$\mathcal{C}_{loss}^{(\infty)}=\mathcal{C}_a\otimes\mathcal{C}_b$ is the two-spin fully dephasing channel as in \cite{dessertaine2026enhancedfaulttolerancephotonicquantum}. The middle two terms of Eq. \eqref{apeq:rho_lossy_2} need more care. Let us consider the term $\mathcal{V}_a\otimes\mathcal{C}_b$, i.e. the photon from the second spin is lost. The spin-photon density state entering the setup reads
\begin{equation}
    (\mathcal{V}_a\otimes\mathcal{C}_b)[\rho]=\sum_{ijkl}\rho_{ij,kl}\ketbra{i}{k}\mathcal{C}\left[\ketbra{j}{l}\right]\otimes a_i^\dagger\fourvac a_k.
\end{equation}
With a single photon as input, the linear setup acts as
\begin{equation}
    2a_i^\dagger\overset{\mathcal{U}_{b}}{\longrightarrow}a_0^\dagger+a_1^\dagger+(-1)^ia_2^\dagger-(-1)^i a_3^\dagger.
\end{equation}
The overall action of the optical setup is therefore
\begin{equation}
    \begin{aligned}
        4\left(\mathcal{U}_{b}\circ(\mathcal{V}_a\otimes\mathcal{C}_b)\right)[\rho]&=\left(\sum_{ijkl}\rho_{ij,kl}\ketbra{i}{k}\mathcal{C}\left[\ketbra{j}{l}\right]\right)\otimes\left(a_0^\dagger\fourvac a_0+a_1^\dagger\fourvac a_1\right)\\
        &+\left(\sum_{ijkl}\rho_{ij,kl}(-1)^{i+k}\ketbra{i}{k}\mathcal{C}\left[\ketbra{j}{l}\right]\right)\otimes\left(a_2^\dagger\fourvac a_2+a_3^\dagger\fourvac a_3\right)\\
        &+(\text{coherent photonic terms}),
    \end{aligned}
\end{equation}
where distinguishability between photons from different spins does not play a role as there is only one photon in the setup. Finally, we can express the previous action with operator acting on the spin part of the density matrix
\begin{equation}
    \begin{aligned}
        \left(\mathcal{U}_{b}\circ(\mathcal{V}_a\otimes\mathcal{C}_b)\right)[\rho]&=\frac{1}{4}\mathcal{C}_b[\rho]\otimes\left(a_0^\dagger\fourvac a_0+a_1^\dagger\fourvac a_1\right)+\frac{1}{4}\Z_a\mathcal{C}_b[\rho]\Z_a\otimes\left(a_2^\dagger\fourvac a_2+a_3^\dagger\fourvac a_3\right)\\
        &+(\text{coherent photonic terms}),
    \end{aligned}
\end{equation}

Photon loss therefore introduces new possible detection patterns. When no photon passes through, we get a single possible pattern where no photon is detected
\begin{equation}
    \begin{aligned}
        \left(\mathcal{U}_{c}\circ\mathcal{U}_{b}\circ(\mathcal{C}_a\otimes\mathcal{C}_b)\right)[\rho]&=\mathcal{C}_{loss}^{(\infty)}[\rho]\otimes
        \ketbra{\overline{0000}}{\overline{0000}}.
    \end{aligned}
\end{equation}
When one photon is lost, four one-photon patterns can be detected at the output
\begin{equation}
    \begin{aligned}
        \left(\mathcal{U}_{c}\circ\mathcal{U}_{b}\circ(\mathcal{V}_a\otimes\mathcal{C}_b)\right)[\rho]&=\frac{1}{4}\mathcal{C}_b[\rho]\otimes\left(\ketbra{\overline{1000}}{\overline{1000}}+\ketbra{\overline{0100}}{\overline{0100}}\right)\\
        &+\frac{1}{4}\Z_a\mathcal{C}_b[\rho]\Z_a\otimes\left(\ketbra{\overline{0010}}{\overline{0010}}+\ketbra{\overline{0001}}{\overline{0001}}\right),
    \end{aligned}
\end{equation}
where we dropped the photonic vacuum for clarity. A similar computation on the second one-photon-lost term of Eq. \eqref{apeq:rho_lossy_2} would yield
\begin{equation}
    \begin{aligned}
        \left(\mathcal{U}_{c}\circ\mathcal{U}_{b}\circ(\mathcal{C}_a\otimes\mathcal{V}_b)\right)[\rho]&=\frac{1}{4}\Z_b\mathcal{C}_a[\rho]\Z_b\otimes\left(\ketbra{\overline{1000}}{\overline{1000}}+\ketbra{\overline{0100}}{\overline{0100}}\right)\\
        &+\frac{1}{4}\mathcal{C}_a[\rho]\otimes\left(\ketbra{\overline{0010}}{\overline{0010}}+\ketbra{\overline{0001}}{\overline{0001}}\right).
    \end{aligned}
\end{equation}
Summing both contributions
\begin{equation}
    \begin{aligned}
        \left(\mathcal{U}_{c}\circ\mathcal{U}_{b}\circ(\mathcal{C}_a\otimes\mathcal{V}_b+\mathcal{V}_a\otimes\mathcal{C}_b)\right)[\rho]&=\frac{1}{2}\Z_b\mathcal{C}_{loss}^{(1)}[\rho]\Z_b\otimes\left(\ketbra{\overline{1000}}{\overline{1000}}+\ketbra{\overline{0100}}{\overline{0100}}\right)\\
        &+\frac{1}{2}\Z_a\mathcal{C}_{loss}^{(1)}[\rho]\Z_a\otimes\left(\ketbra{\overline{0010}}{\overline{0010}}+\ketbra{\overline{0001}}{\overline{0001}}\right),
    \end{aligned}
    \label{apeq:loss1_patterns_rus}
\end{equation}
where $\mathcal{C}_{loss}^{(1)}=(\mathcal{C}_a+\mathcal{C}_b)/2$ as in \cite{dessertaine2026enhancedfaulttolerancephotonicquantum}. 

Now, we recall that, in the register, $\log_2\lceil N_{RUS}\rceil$ bits are dedicated to tracking the number of one photon loss events and whether, labeled $k$ in the register, and a single bit $e$, recording whether a two-photon loss event occurred at any point. The tracking logic $k$ and $e$ follows the behavior of loss channels described in \cite{dessertaine2026enhancedfaulttolerancephotonicquantum}. First, $\mathcal{C}_{loss}^{(k+1)}=\mathcal{C}_{loss}^{(1)}\circ\mathcal{C}_{loss}^{(k)}=\mathcal{C}_{loss}^{(k)}\circ\mathcal{C}_{loss}^{(1)}$ implies that any one-photon loss event increases $k$ by one. Second, $\mathcal{C}_{loss}^{(\infty)}\circ\mathcal{C}_{loss}^{(k)}=\mathcal{C}_{loss}^{(k)}\circ\mathcal{C}_{loss}^{(\infty)}=\mathcal{C}_{loss}^{(\infty)}$, implies that any two-photon loss event absorbs the effect of any previous and future losses. This can be accounted for in the LUT as
\begin{equation}
    \begin{aligned}
        \left.\begin{matrix}
        \ket{\overline{1000}}\\
        \ket{\overline{0100}}
        \end{matrix}\right\}&\overset{\mathcal{P}}{\longrightarrow}\left(\registerseven{0}{z_a}{(1\oplus z_b)}{s+1}{\left[(k+1)\delta_{e0}\right]}{e}{0}\right),\\
        \left.\begin{matrix}
        \ket{\overline{0010}}\\
        \ket{\overline{0001}}
        \end{matrix}\right\}&\overset{\mathcal{P}}{\longrightarrow}\left(\registerseven{0}{(1\oplus z_a)}{z_b}{s+1}{\left[(k+1)\delta_{e0}\right]}{e}{0}\right),\\
        \ket{\overline{0000}}&\overset{\mathcal{P}}{\longrightarrow}\left(\registerseven{0}{z_a}{z_b}{s+1}{0}{1}{0}\right).
    \end{aligned}
\end{equation}
where we also accounted for the tracking of corrections and time to succeed increment. After loss events, the stop bit is still set to $0$ as loss does not affect the $ZZ$ parity measurement and it is worth continuing the cycle \cite{dessertaine2026enhancedfaulttolerancephotonicquantum}. We also need to prescribe the actions of the other patterns on the loss tracking bits. All repeat type patterns do not affect them, such that the LUT is unchanged for patterns where two photons are seen in the pair of modes $0/1$ or $2/3$. However, after a successful measurement, all loss channels become equivalent to a dephasing on either spin since
\begin{equation}
    \Pi_{\pm}\mathcal{C}_{loss}^{(k)}[\rho]\Pi_{\pm}=\mathcal{C}_{a}[\Pi_{\pm}\rho\Pi_{\pm}]=\mathcal{C}_{b}[\Pi_{\pm}\rho\Pi_{\pm}],
\end{equation}
where $k$ can be any integer including $\infty$ and using the fact that $\pm\Z_a\Z_b$ stabilizes the quantum state after the parity measurement. Intuitively, after the measurement any prior loss channel erases the effective qubit encoded in the $ZZ$ repetition code. We can thus toggle bit $e$ to account for any prior loss channel after a measurement, and set the counting bits to $0$. Therefore, the action of successful patterns on loss bits is 
\begin{equation}
    \begin{aligned}
        \left.\begin{matrix}
            \ket{\overline{1010}}\\
            \ket{\overline{0101}}
        \end{matrix}\right\}&\overset{\mathcal{P}}{\longrightarrow}\left(\registerseven{0}{z_a}{z_b}{s+1}{0}{(e\vee\mathds{1}_{k>0})}{1}\right)\\
        \left.\begin{matrix}
            \ket{\overline{1010}}\\
            \ket{\overline{0101}}
        \end{matrix}\right\}&\overset{\mathcal{P}}{\longrightarrow}\left(\registerseven{1}{z_a}{z_b}{s+1}{0}{(e\vee\mathds{1}_{k>0})}{1}\right),
    \end{aligned}
\end{equation}

\subsubsection{RUS attempt with losses}

We will denote with $p_r$ and $p_s$ the repeat (here repeat means detecting neither a success nor some loss) and success probabilities $p_r=p_s=(1-\varepsilon)^2/2$, where we can recover the lossless values for $\varepsilon=0$. We will denote with $p_1=2\varepsilon(1-\varepsilon)$ and $p_2=\varepsilon^2$ the probabilities to lose one or two photons respectively, and $p_l=p_1+p_2$ the probability to record a loss event. With the previous computations, we have all the ingredients to account for the effect of losses on RUS trials. A single trial now reads
\begin{equation}
    \begin{aligned}
        \mathcal{U}^{(1)}[\rho]&=p_r\rho\otimes\left(\frac{\register{0011000}+\register{0101000}}{2}\right)+p_1\mathcal{C}_{loss}^{(1)}[\rho]\otimes\left(\frac{\register{0011100}+\register{0101100}}{2}\right)\\
        &+p_2\mathcal{C}_{loss}^{(\infty)}[\rho]\otimes\register{0001010}+p_s\mzz[\rho]\otimes \register{001001}.\\
    \end{aligned}
\end{equation}
Repeating the RUS protocol a second time would yield
\begin{equation}
    \begin{aligned}
        \mathcal{U}^{(2)}[\rho]&=p_r^2\rho\otimes\left(\frac{\register{0002000}+\register{0112000}}{2}\right)+2p_1p_r\mathcal{C}_{loss}^{(1)}[\rho]\otimes\left(\frac{\register{0002100}+\register{0112100}}{2}\right)\\
        &+p_1^2\mathcal{C}_{loss}^{(2)}[\rho]\otimes \left(\frac{\register{0002200}+\register{0112200}}{2}\right)\\
        &+p_2\mathcal{C}_{loss}^{(\infty)}[\rho]\otimes\left(p_2\register{0002010}+2(p_r+p_1)\frac{\register{0012010}+\register{0102010}}{2}\right)\\
        &+p_s(\mathcal{C}\circ\mzz)[\rho]\otimes \left(p_2\register{002011}+p_1\frac{\register{012011}+\register{102011}}{2}\right)\\
        &+p_s\mzz[\rho]\otimes \left(\register{001001}+p_r\frac{\register{012001}+\register{102001}}{2}\right).\\
    \end{aligned}
\end{equation}

\subsection{Emission errors}

Emission errors are modeled with a bit-flip on the spin $\mathcal{B}_e[\rho]=(1-p_e)\rho+p_e\X\rho\X$ applied after emission. This modifies the emission step such that
$$\mathcal{U}_{a}\longrightarrow\mathcal{E}\circ\mathcal{U}_{a},$$
with $\mathcal{E}=\mathcal{B}_e^{\otimes 2}$. From the noisy post-emission state
\begin{equation}
    (\mathcal{E}\circ\mathcal{U}_{a})[\rho]=\sum_{ijkl}\rho_{ij,kl}\mathcal{E}[\ketbra{ij}{kl}]\otimes a_i^\dagger a_{j+2}^{\dagger}\fourvac a_k a_{l+2},
\end{equation}
we see that the emission errors will not affect the way photons interfere nor are detected, such that we can directly deduce the cycle action
\begin{equation}
\begin{aligned}
    \mathcal{U}^{(1)}[\rho]&=p_r\mathcal{E}[\rho]\otimes\left(\frac{\register{0011000}+\register{0101000}}{2}\right)+p_s(\mathcal{E}\circ\mzz)[\rho]\otimes \register{001001}.
\end{aligned}
\end{equation}
Repeating the cycle a second time would yield
\begin{equation}
\begin{aligned}
    \mathcal{U}^{(2)}[\rho]&=p_r^2\mathcal{E}^{(2)}\rho\otimes\left(\frac{\register{0002000}+\register{0002000}}{2}\right)+p_s(\mathcal{E}\circ\mzz)[\rho]\otimes \register{001001}\\
    &+p_rp_s(\mathcal{E}\circ\mzz\circ\mathcal{E})[\rho]\left(\frac{\register{012001}+\register{102001}}{2}\right).
\end{aligned}
\label{apeq:two_trials_with_em}
\end{equation}
We see from this second equation that emission error now split the successful branches into different noisy ones of the form $\mathcal{E}\circ\mzz\circ\mathcal{E}^{(s-1)}$ with $s$ the number of cycles to succeed. With this model for emission, error channels are Pauli diagonal, such that loss can commute through and act in the same way as described in Appendix \ref{ap:rus_photon_loss}.

%% file: sections/appendices/ap_spam.tex
\section{State Preparation And Measurement (SPAM)}
\label{ap:spam}

The ideal quantum instruments realizing $Z$-basis SPAM are 
\begin{align*}
    \mathsf{M}_{Z}[\rho]&=\pi_+\rho\pi_+\otimes(0)+\pi_-\rho\pi_-\otimes(1):=\rho_{00}\ketbra{0}{0}\otimes(0)+\rho_{11}\ketbra{1}\otimes(1)\\
    \mathsf{R}_{Z}[\rho]&=\ketbra{0},
\end{align*}
with $\pi_{\pm}=(\Id+\Z)/2$. In SPOQC, $Z$-basis SPAM is done by emitting and measuring the polarization of the photon, or equivalently, its path. This performs a projective $Z$ measurement of the spin. Here, only two photonic modes are required since there are no interference with other photons. The linear optical setup to perform SPAM implements the identity on the modes. The detection step implements the POVM $\{\ketbra{\overline{n_0 n_1}}, n_0,n_1\in\mathbb{N}\}$, and the interpretation step associates occupancy measurements $\ketc{10}/\ketc{01}$ to measurement records $\ketc{0}/\ketc{1}$. 

\subsection{Noiseless SPAM}

In the absence of noise, emitting a photon and detecting performs the transformation
\begin{equation}
    \rho\longrightarrow\rho_{00}\ketbra{0}\otimes\ketbra{\overline{10}}{\overline{10}}+\rho_{11}\ketbra{1}\otimes\ketbra{\overline{01}}{\overline{01}},
\end{equation}
which readily turns into the ideal measurement instrument once occupancy vectors are interpreted as measurement records. For reset, one can modify the interpretation step to track a possible $\X$ correction whenever the measurement yields the $\ket{1}$ state. We see that, in the absence of noise, the process is deterministic and need not be repeated as the RUS gate.

\subsection{Photon loss}
\label{ap:loss_spam}

Replacing the emission operator with the lossy one, we get after photon detection
\begin{equation}
    \rho\longrightarrow(1-\varepsilon)\rho_{00}\ketbra{0}\otimes\ketbra{\overline{10}}{\overline{10}}+\rho_{11}\ketbra{1}\otimes\ketbra{\overline{01}}{\overline{01}}+\varepsilon\mathcal{C}[\rho]\otimes\ketbra{\overline{00}}\otimes\ketbra{\overline{00}}{\overline{00}}.
    \label{apeq:lossy_spam_occ}
\end{equation}
Whenever the photon is lost, we need to repeat the process. We add a stopping bit to the classical register and complement the LUT for SPAM such that 
\begin{equation}
    \begin{aligned}
        \ket{\overline{10}}\rightarrow&(0\,1)\\
        \ket{\overline{01}}\rightarrow&(1\,1)\\
        \ket{\overline{00}}\rightarrow&(0\,0),
    \end{aligned}
\end{equation}
where the measurement record is interpreted whenever the stopping bit is toggled. Equation \eqref{apeq:lossy_spam_occ} therefore rewrites as
\begin{equation}
    \rho\longrightarrow(1-\varepsilon)\mathsf{M}_Z[\rho]\otimes(1)+\varepsilon\mathcal{C}[\rho]\otimes(0\,0),
\end{equation}
where we discarded photonic vaccum. Repeating the SPAM cycle a second time yields
\begin{equation}
    \rho\longrightarrow(1-\varepsilon)\mathsf{M}_Z[\rho]\otimes(1)+\varepsilon(1-\varepsilon)\mathsf{M}_Z[\mathcal{C}[\rho]]\otimes(1)+\varepsilon^2\mathcal{C}^{(2)}[\rho]\otimes(0\,0).
\end{equation}
Using $\mathsf{M}_Z\circ\mathcal{C}=\mathcal{C}\circ\mathsf{M}_Z=\mathsf{M}_Z$ and $\mathcal{C}^{(k)}=\mathcal{C}$, we get
\begin{equation}
    \rho\longrightarrow(1-\varepsilon^2)\mathsf{M}_Z[\rho]\otimes(1)+\varepsilon^2\mathcal{C}[\rho]\otimes(0\,0),
\end{equation}
which generalizes to $N_{SPAM}$ cycles
\begin{equation}
    \rho\longrightarrow(1-\varepsilon^{N_{SPAM}})\mathsf{M}_Z[\rho]\otimes(1)+\varepsilon^{N_{SPAM}}\mathcal{C}[\rho]\otimes(0\,0).
    \label{apeq:lossy_spam}
\end{equation}
Because of photon loss, there is a probability $\varepsilon^{N_{SPAM}}$ to not perform SPAM, which can be interpreted as a measurement whose record was lost 
$$\rho_{00}\ketbra{0}\otimes\frac{(0)+(1)}{2}+\rho_{11}\ketbra{1}\otimes\frac{(0)+(1)}{2}=\mathcal{C}[\rho]\otimes\frac{(0)+(1)}{2}.$$
For reset, as we should track a possible $\X$ correction when $\ketc{m}=\ketc{1}$ and then discard the measurement, we get, from the previous expression
$$\rho_{00}\ketbra{0}\otimes\frac{(0)+(1)}{2}+\rho_{11}\ketbra{1}\otimes\frac{(0)+(1)}{2}\rightarrow\frac{\Id}{2},$$
which corresponds to the fully depolarizing channel whenever all photons are lost.

\subsection{Emission errors}

Emission errors will play a similar role as with the RUS gate. With an additional bit tracking the number of trials for successful SPAM, Eq. \eqref{apeq:lossy_spam} generalizes to emission errors as  
\begin{equation}
    \rho\longrightarrow(1-\varepsilon)\sum_{s=1}^{N_{SPAM}}\varepsilon^{s-1}\left(\mathcal{B}_e\circ\mathsf{M}_Z\circ\mathcal{B}_e^{(s-1)}\right)[\rho]\otimes(s\,1)+\varepsilon^{N_{SPAM}}\mathcal{B}_e^{(N_{SPAM})}\mathcal{C}[\rho]\otimes(0\,N_{SPAM}\,0).
    \label{apeq:lossy_spam}
\end{equation}

%% file: sections/appendices/ap_adaptive_rus.tex
\section{Adaptive RUS}
\label{ap:adaptive RUS}

\begin{figure*}[t]
    \centering
    \includegraphics[width=\linewidth]{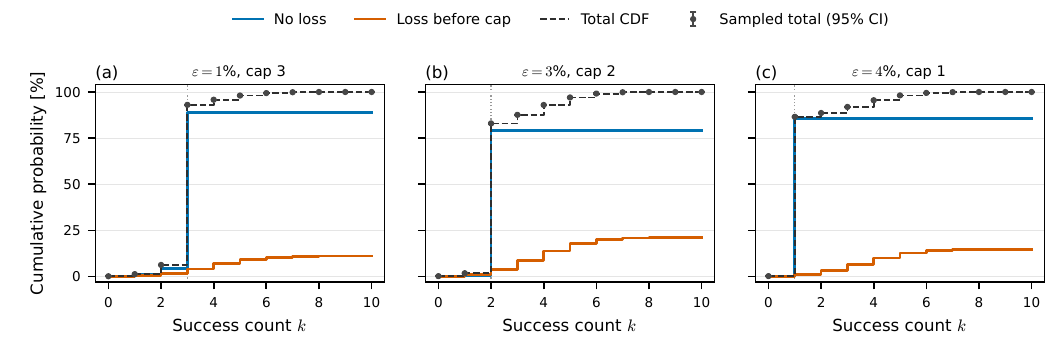}
    \caption{Theoretical and empirical cumulative distribution functions (CDF) $\mathbb{P}[S\leq s]$ for several pairs of loss and success cap number. We show the splitting between RUS history where some loss or no loss events were recorded before the success cap. Markers with error bars show empirical data points generated by the sampler used in simulations.}
    \label{fig:success_distribution}
\end{figure*}

Let $q$ be the cap on the number of successes, $T$ the total number of trials (we change notation from $N_{RUS}$ in the main text for spacing), and let $S$ be the random variable encoding the number of successes. In the adaptive RUS protocol, the probability that the number of successes is less than $q$ follows a simple binomial distribution
\begin{align}
    \mathbb{P}[S=s<q]&=\binom{T}{s}p_s^s(1-p_s)^{T-s}\\
\intertext{since before the cap, there is no modification to the standard protocol. However, the probability to get a number of successes higher than $q$ is non-zero now thanks to the lossy events. The probability of these events is}
    \mathbb{P}[S=s>q]&=p_s^{s}\sum_{n=q}^{T-s+q}\binom{n-1}{q-1}\binom{T-n}{s-q}\left((1-p_s)^{n-q}-p_r^{n-q}\right)(1-p_s)^{T-n-s+q}\\
\intertext{when we need to consider that, before the cap (that happens at the $n$th trial in the sum) a loss event must have been recorded. Finally, the probability to get exactly $q$ successes sums both contributions}
    \mathbb{P}[S=q]&=p_s^{s}\sum_{n=q}^{T}\binom{n-1}{q-1}\left[\left((1-p_s)^{n-q}-p_r^{n-q}\right)(1-p_s)^{T-n}+p_r^{n-q}\right].\\
\end{align}
Figure \ref{fig:success_distribution} shows the distributions, both empirical and theoretical, of $S$ for different values of loss and success cap. From this, one can compute the values from Table \ref{tab:probability} in the main text, and also correctly sample the outcomes of the adaptive RUS protocols to simulate the fault-tolerant curve from Figure \ref{fig:adaptive_rus_protocol}.

%% file: sections/appendices/ap_simulations.tex
\section{Simulations}
\label{ap:simulations}

The simulation pipeline for this paper generalizes the one described in \cite{dessertaine2026enhancedfaulttolerancephotonicquantum}. SPOQC simulations need to account for the different heralded branches of the RUS and SPAM gates described in Appendix \ref{ap:rus} and \ref{ap:spam}. For this, we devise an overlay of Stim \cite{gidney2021stim} that samples, for each two-qubit $ZZ$ measurement and SPAM, a representative trajectory with a precomputed probability. Using Stim's text notations for circuits, the overlay transforms a $ZZ$ parity measurement as

\begin{align}
    \texttt{MZZ a b}\quad &\longrightarrow\quad
    \left\{\quad\begin{matrix*}[l]
        \begin{matrix*}[l]
            \texttt{X\_ERROR($p_{e,k-1}$) a b }\\
            \texttt{MZZ($D/2$) a b}\\
            \texttt{X\_ERROR($p_{e,1}$) a b }\\
        \end{matrix*} & \text{with probability $q_0(k)$, $k\in[[1, N_{RUS}]]$,}\\[2.5em]
        \begin{matrix*}[l]
            \texttt{X\_ERROR($p_{e,k-1}$) a b }\\
            \texttt{MZZ($D/2$) a b}\\
            \texttt{X\_ERROR($p_{e,1}$) a b }\\
            \texttt{Z\_ERROR(0.5) a b } 
        \end{matrix*} & \text{with probability $q_e(k)$, $k\in[[1, N_{RUS}]]$,}\\[3em]
        \begin{matrix*}[l]
            \texttt{X\_ERROR($p_{e,N_{RUS}}$) a b }\\
            \texttt{MZZ(0.5) a b}\\
            \texttt{Z\_ERROR(0.5) a b }
        \end{matrix*} & \text{with probability $q_a(N_{RUS})$, $k\in[[1, N_{RUS}]]$,}
    \end{matrix*}\right.\\
    \intertext{with $q_0(k)=p_sp_r^{k-1}$ the probability to succeed after $k$ cycles of the RUS gate without any loss events, $q_e(k)=p_s\left((1-p_s)^{k-1}-p_r^{k-1}\right)$ the probability to succeed after $k$ cycles with loss events, and $q_a(N_{RUS})=(1-p_s)^{N_{RUS}}$ the probability not to succeed after $N_{RUS}$ cycles. Single qubit resets are mapped to}
    \texttt{RZ a}\quad &\longrightarrow\quad
    \left\{\quad\begin{matrix*}[l]
        \begin{matrix*}[l]
            \texttt{RZ a}\\
            \texttt{X\_ERROR($p_{e,1}$) a}
        \end{matrix*} & \text{with probability $1-\varepsilon^{N_{SPAM}}$,}\\[1.5em]
        \begin{matrix*}[l]
            \texttt{RZ a}\\
            \texttt{DEPOLARIZE1(0.75) a}
        \end{matrix*} & \text{with probability $\varepsilon^{N_{SPAM}}$,}
    \end{matrix*}\right.\\
    \intertext{where the first case accounts for a successful reset $N_{SPAM}$ trials and the second for a failed reset in $N_{SPAM}$ trials. As shown in Appendix \ref{ap:spam}, a failed reset should just yield a fully depolarized qubit. Here we still put a reset line in the circuit as to not change initial detectors since the full depolarization of the qubit yields the same state with or without reset. Finally, single qubit measurements are mapped to}
    \texttt{MZ a}\quad &\longrightarrow\quad
    \left\{\quad\begin{matrix*}[l]
        \begin{matrix*}[l]
            \texttt{X\_ERROR($p_{e,k-1}$) a}\\
            \texttt{MZ a}\\
            \texttt{X\_ERROR($p_{e,1}$) a}
        \end{matrix*} & \text{with probability $\varepsilon^{k}(1-\varepsilon)$, $k\in[[1,N_{SPAM}]]$,}\\[2.5em]
        \begin{matrix*}[l]
            \texttt{X\_ERROR($p_{e,N_{SPAM}}$) a}\\
            \texttt{MZ(0.5) a}\\
        \end{matrix*} & \text{with probability $\varepsilon^{N_{SPAM}}$,}
    \end{matrix*}\right.
\end{align}
where the first case accounts for a successful measurement in $k$ attempts, and the second for a failed measurement within $N_{SPAM}$ attempts.